\documentclass[apj,twocolumn,twocolappendix,numberedappendix]{openjournal}
\usepackage{newtxtext,newtxmath,enumitem,multirow,ctable,verbatim}
\usepackage[T1]{fontenc}
\usepackage[dvipsnames]{xcolor}
\usepackage[breaklinks,colorlinks,citecolor=blue,urlcolor=blue]{hyperref}

\newcommand{\pfh}[1]{\textcolor{red}{#1}}

\newcommand{\bhat}{\hat{\bf b}}

\newcommand{\paperone}{Paper {\small I}}
\newcommand{\papertwo}{Paper {\small II}}
\newcommand{\paperthree}{Paper {\small III}}

\newcommand{\orcidauthor}[3]{\author{\href{http://orcid.org/#1}{#2$^{#3}$}}}

\shorttitle{CRs and Multiphase Gas in CCs}
\shortauthors{Hopkins et al.}

\begin{document}

\title{\vspace{-0.8cm}Multi-Phase Gas Emission in Cool Core Clusters: \\ Evidence for Cosmic Ray-Dominated Cool Cores\vspace{-1.5cm}}

\orcidauthor{0000-0003-3729-1684}{Philip F. Hopkins}{1*}
\orcidauthor{0000-0002-1616-5649}{Emily M. Silich}{1}
\orcidauthor{0000-0002-8213-3784}{Jack Sayers}{1}
\orcidauthor{0000-0002-7484-2695}{Sam B. Ponnada}{2}
\orcidauthor{0000-0002-1159-4882}{Isabel S. Sands}{3}
\affiliation{$^{1}$Division of Physics, Mathematics, and Astronomy, California Institute of Technology, Pasadena, CA 91125, USA}
\affiliation{$^{2}$Department of Physics and Astronomy, Chalmers University of Technology, Gothenburg, Sweden}
\affiliation{$^{3}$Department of Physics and Kavli Institute for Astrophysics and Space Research, MIT, Cambridge, MA 02139, USA}

\thanks{$^*$E-mail: \href{mailto:phopkins@caltech.edu}{phopkins@caltech.edu}},

\begin{abstract}
X-ray strong cool-core (SCC) clusters, like Perseus, often have multi-phase atomic/molecular gas within their CCs ($\lesssim 50\,$kpc), which exhibit extreme excitation/ionization properties. In standard models which assume the X-ray emission is entirely thermal, these and other properties of the multi-phase gas are challenging to explain, and require all the cooler gas be highly out-of-equilibrium, emitting in thin surface ``skin'' layers, supported by extremely strong magnetic fields ($\beta \sim 1$) with fine-tuned geometry, mixed in and out of denser columns (to be ionized by hot thermal electrons in the cluster) extremely rapidly (timescales $\lesssim 100\,$yr) with overall exchange into/out of molecular phases as rates $\sim 1000\,{\rm M_{\odot}\,yr^{-1}}$. It has recently been shown that the radio and X-ray properties of the same clusters could be naturally explained by ancient ($\gtrsim$\,Gyr-old) cosmic ray (CR) halos (ACRHs) contributing to the apparent SCC luminosity via inverse Compton (IC) scattering. In these models, the observed multi-phase gas properties emerge naturally from standard ``onion-skin'' models (assuming local chemical and thermal equilibrium) owing to elevated low-energy CR ionization rates. A key difference is that CRs can penetrate columns $\gtrsim 10^{24}\,{\rm cm^{-2}}$, while other sources of ionization (e.g.\ keV thermal electrons) are stopped by columns $\gtrsim 10^{18}\,{\rm cm^{-2}}$. ACRHs also imply large CR pressure in the SCC center, which drives buoyant motions of the multiphase gas, lifts the requirement of local thermal pressure equilibrium (allowing for a broader range of stable phases observed), and alleviates the ``cooling flow problem.''
\end{abstract}


\maketitle

\section{Introduction}
\label{sec:intro}

The cluster ``cooling flow'' (CF) problem is one of the most important open questions in our understanding of the baryon cycle, galaxy formation and quenching, cluster dynamics and evolution, and links AGN/supermassive black hole (BH) ``feedback'' to circumgalactic medium (CGM) or intracluster medium (ICM) processes spanning scales from $\sim 1\,$au (the near-horizon launching scale of jets) to the scale of clusters themselves at $\sim 1$\,Mpc \citep[for reviews, see][]{mcnamara:2007.agn.cooling.flow.review.cavity.jet.power.vs.xray.luminosity.scalings.emph.compilation,ferrari:2008.radio.cluster.review.obs,hudson:2010.cool.core.cluster.review.central.properties.temperature.entropy.coolingtime.definition.coolcore.basic.scalings.size.luminosity.mdot,fabian:2012.agn.fb.obs.review,vanweeren:2019.cluster.radio.review,eckert:2021.agn.feedback.galaxy.groups.review.challenges.theory.obs.producing.realistic.coolcores,ruszkowski.pfrommer:cr.review.broad.cr.physics,harrison:2024.agn.feedback.review}.  
The strongest cool-core (SCC) clusters exhibit apparent X-ray cooling luminosities interior to their cooling radii (where the inferred cooling time from the X-ray emission falls below $\lesssim 7$\,Gyr) in excess of $\gtrsim 10^{45}\,{\rm erg\,s^{-1}}$, naively implying cooling rates into cold gas phases and onto the galaxies of $\gtrsim 1000\,{\rm M_{\odot}\,yr^{-1}}$, but the essence of the CF problem is that the measured reservoir of actual cool/cold gas, star-formation rates, mass inflow rates, and many other constraints all show that the ``real'' cooling rate is smaller by at least a factor of $\sim 100$  \citep{fabian:1994.cluster.cooling.flows.review,fabian:2002.classical.cooling.flow.problem.obs.definition.missing.lum.profile.of.mdot.vs.r.wrong}. 
Indeed most ``typical'' CCs by number (clusters like Virgo, Centaurus, Fornax, Ophiuchus, or groups like HGC 62 and many others) show essentially no evidence for any recent cooling, star formation, dust or molecular/atomic gas, or warm gas at temperatures $\lesssim 0.1\,$keV ($\lesssim 10^{6}\,$K) in their CGM (e.g.\ outside of the central $\sim$\,kpc of their brightest cluster galaxy [BCG] interstellar medium [ISM]; \citealt{valluri:1996.hgc.62.halpha.very.low.just.stellar.illumination,gallagher:2008.hcg.group.dust.ir.sfr.constraints,mittal:2011.centaurus.central.cool.gas.dynamics,hoffer:2012.uv.ir.sfrs.bcgs.compilation,sparks:2012.cool.gas.virgo.m87.confined.low.mass,hamer:2012.ophiuchus.other.clusters.halpha.weak.and.offset,werner:2013.virgo.cold.gas.low.mass.low.column.confined.center,werner:2014.cold.gas.giant.ellipticals.low.mass.all.ism,alighieri:2013.clusters.early.types.dust.content.survey.in.virgo,salome:2016.centaurus.molecular.atomic.gas.low.sfe,lakhchaura:2018.cluster.giant.es.xray.lum.and.radio.and.cold.gas.estimates.halpha,boselli:2019.virgo.ionized.gas.halpha.filament.measurements.low.mass.sfr,olivares:2019.cold.gas.filament.coolcore.compilation.small.to.large.mass.small.centaurus,rose:2019.bcg.molecular.gas.nuclei.estimates,richtler:2020.fornax.cluster.bcg.dust.atomic.gas.all.from.stellar.mass.loss}). 

However, the most extreme SCCs (like Perseus, the brightest and closest X-ray SCC) do show clear evidence for some multi-phase, cooler gas at temperatures $\sim 10-10^{4}$\,K (as compared to the diffuse cluster gas at several keV, or $\sim 10^{8}\,$K), including recombining ionized gas (H$\alpha$), atomic gas (in HI and ionized atomic metals like C$^{+}$, O$^{+}$, etc.), dust, and molecular phases (H$_{2}$, CO, HCN, HCO, etc.), distributed throughout/embedded within those hotter phases at cluster-centric radii out to $\sim 30-50\,$kpc \citep{conselice:2001.ngc.1275.perseus.halpha.emission.broad.properties,salome:2003.molecular.gas.cooling.flow.clusters.similar.to.perseus,salome:2006.perseus.co.halpha.overall.to.50.kpc.and.cospatial.with.HI.inflow.outflow.like.bouyant.in.inflow,salome:2008.perseus.co.to.50.kpc.molec.gas.mass.estimate,salome:2011.extended.molecular.gas.around.perseus.cluster.core,johnstone:2007.warm.h2.emission.in.clusters.ccs,mittal:2012.perseus.core.atomic.gas.dust.mass.cold.atomic.lines.to.25.kpc.densities.temperatures.ionization,lim:2017.perseus.molecular.gas.particle.ionization.strong.magnetic.fields.skins.invoked,vantyghem:2017.13co.detection.molecular.gas.clusters.direct.column.and.mass,rajpurohit:2025.ngc.5044.atomic.cold.HI.masses.columns.densities}. But the properties of this gas are puzzling. There is little mass ($\lesssim 10^{9}\,M_{\odot}$) compared to the CF model predictions; it does not appear to be in thermal pressure equilibrium with ambient gas (where measurements of the cold-phase pressure are possible); and, perhaps most notably, it exhibits extreme excitation and ionization properties, indicating that these phases are ionized and excited primarily by high-energy ($\gg$\,eV) particles with an ionizing intensity $\sim 10^{2}-10^{6}$ times stronger than the typical local interstellar medium (LISM) background \citep{ferland:2008.molecular.emission.in.cooling.flow.filaments.shielding.excitation.models,ferland:2009.particle.ionization.needed.for.molecular.line.emission.in.cc.perseus,salome:2011.extended.molecular.gas.around.perseus.cluster.core,bayet:2011.cosmic.ray.heating.needed.molecular.lines.in.perseus,canning:2016.Halpha.CII.OI.CO.modeling.excitation.line.ratios.skin.depths.extreme.excitation.cold.atomic.gas,vantyghem:2017.13co.detection.molecular.gas.clusters.direct.column.and.mass}. Indeed, many studies including those above have specifically noted that the line spectra/excitation/ionization/emission properties of these cooler phases are more similar to those observed in the same phases in the Crab pulsar wind nebula (PWN), as compared to the ``typical'' ISM of a Local Group Galaxy.

In the ISM, in both ``normal'' neutral gas (e.g.\ GMCs) but especially in regions like the Crab, and in nearby starburst galaxies or AGN nuclei which exhibit similar excitation/ionization patterns, the excitation/ionization of dense neutral phases is dominated by cosmic rays (CRs) -- i.e.\ high-energy electrons and/or protons with energies MeV-GeV \citep[for reviews, see][]{wolfire:1995.neutral.ism.phases,padovani:2009.cr.ionization.gmc.rates.model.w.alt.sources,gabici:2022.low.energy.cr.ionization.review,owen:2023.cr.review.galaxies.feedback}. 
In the diffuse, warm, well-ionized medium, thermal particles and ionizing photons vastly outnumber CRs, but these have very limited ``penetrating power'' and are exponentially attenuated by neutral gas column densities $N_{\rm H} \lesssim 10^{17}\,{\rm cm^{-2}}$, while CRs travel much further \citep[e.g.\ at least to columns $\sim 10^{24}\,{\rm cm^{-2}}$][]{padovani:2009.cr.ionization.gmc.rates.model.w.alt.sources,indriolo:2012.cr.ionization.rate.vs.cloud.column,padovani:2020.cr.low.energy.ionization.fx.on.sf,bialy:2022.cr.ionization.rate.estimators.h2,sabatini:2023.cr.ionization.highmass.sf.regions,socci:2024.orion.cr.ionization.vs.column}. 
The CR ionization rate is observed to be enhanced by factors $\sim 10^{2}-10^{7}$ relative to the LISM rate\footnote{The LISM CR ionization rate reconstructed from observed CR spectra \citep{cummings:2016.voyager.1.cr.spectra} or inferred from observations of diffuse molecular gas in nearby LISM molecular clouds \citep{padovani:2009.cr.ionization.gmc.rates.model.w.alt.sources}, usually defined as  $\zeta_{0} \sim 10^{-17}-10^{-16}\,{\rm s^{-1}}$, is sometimes referred to as the ``Galactic'' CR ionization rate. But given the orders-of-magnitude variation in $\zeta$ seen within the Galaxy, and systematic variation with e.g.\ galacto-centric distance, we will refer to this as the ``LISM rate'' throughout. We define this following \citet{ferland:2008.molecular.emission.in.cooling.flow.filaments.shielding.excitation.models} as $\zeta_{0} \equiv 3 \times 10^{-17}\,{\rm s^{-1}}$.}
 in regions which are known (from e.g.\ synchrotron, $\gamma$-rays, or other diagnostics) to have correspondingly elevated CR densities near sources, such as the Galactic center \citep{indriolo:2015.cr.ionization.rate.vs.galactic.radius,padovani:2020.cr.low.energy.ionization.fx.on.sf}, 
near-field regions of high-mass star formation \citep{sabatini:2023.cr.ionization.highmass.sf.regions}, 
starburst galaxies and galaxy nuclei \citep{holdship:2022.cosmic.ray.starburst.ionization.strong.enhancement.seen,krumholz:2023.cosmic.ray.ionization.gamma.ray.loss.budgets,phan:2024.cr.ionization.enhancements.in.starburst.nuclei}, 
AGN \citep{koutsoumpou:2025.cr.ionization.agn.starburst.galaxies.very.plausible.high.ion.conditions}, and 
pulsar wind nebulae like the Crab \citep{barlow:2013.crab.nebula.strong.cr.ionization,richardson:2013.cr.h2.ionization.excitation.cosmic.rays,priestley:2017.crab.molecular.cr.ionization.models,wootten:2022.crab.molecular.clouds.cr.ionization.other.gas.properties}. 

But SCC centers contain perhaps the most prodigious CR sources in the Universe, as seen in their radio and $\gamma$-ray emission, with CR kinetic luminosities and jet powers comparable to (and apparently correlated with) their X-ray cooling luminosities \citep{rafferty:2007.xray.radio.cluster.data.compilation,mcnamara:2007.agn.cooling.flow.review.cavity.jet.power.vs.xray.luminosity.scalings.emph.compilation,sun:2009.every.radio.agn.has.xray.cc.strong.lradio.lxray.connection.clusters.all.xray.agns.also.radio.agns,osullivan:2011.radio.jet.power.radio.emission.and.xray.cooling.luminosities,hlavacek.larrondi:2012.expanding.sample.luminous.clusters.xray.cooling.luminosity.vs.radio.cavity.jet.power,liu:2024.strong.lradio.lxray.connection.luminous.cool.cores.strong.central.xray.only.when.strong.radio.source}. 
In Perseus for example, the BCG (NGC 1275/3C 84) is also one of the brightest known $\gamma$-ray sources and has an estimated CR lepton production rate in the radio core of $\gtrsim 10^{45}\,{\rm erg\,s^{-1}}$ \citep{tavecchio:2014.jet.leptonic.luminosity.ngc.1275.2e45,hodgson:2021.perseus.jet.minimum.kinetic.luminosity.gamma.rays}. 
This naively implies that (ignoring losses) gas at a distance of $\sim 100\,{\rm kpc}\,v_{\rm st,\,100}^{-1/2}$ (where $v_{\rm st,\,100}\equiv v_{\rm st}/100\,{\rm km\,s^{-1}}$ represents the CGM CR bulk streaming speed) from NGC 1275 will see the same CR intensity as the observed gas at $\sim 1.7$\,pc from the Crab pulsar (kinetic $L_{\rm crab} \sim 4\times10^{38}\,{\rm erg\,s^{-1}}$). 
And indeed, the observed low-frequency radio ``minihalo'' in Perseus (brightest at $\lesssim 100\,$MHz, \citealt{blundell:2002.perseus.74mhz.vla.obs,kassim:2007.74.mhz.sources.compilation,vanweeren:2024.perseus.giant.radio.halo.filled.electrons.just.tiny.fraction.high.energy}) has an intensity at $\sim 20-50\,$kpc which implies a sub-GeV CR energy density and ionization rate at the same radii at least $\gtrsim 100$ times larger than the LISM rate \citep{hopkins:2025.cr.ic.perseus}.
So it seems natural that CRs would indeed produce the observed excitation.
Moreover, this CR energy density in these SCC environments would imply CR pressures comparable to or larger than gas thermal pressures (at radii $\lesssim 50\,$kpc), which in turn would immediately explain the deviations from thermal pressure equilibrium and other unusual aspects of the phases observed \citep[see][]{Rusz17,Buts18,butsky:2020.cr.fx.thermal.instab.cgm,ji:fire.cr.cgm,ji:20.virial.shocks.suppressed.cr.dominated.halos,su:turb.crs.quench,su:2021.agn.jet.params.vs.quenching,hopkins:2020.cr.outflows.to.mpc.scales,hopkins:2020.cr.transport.model.fx.galform,hopkins:cr.transport.constraints.from.galaxies,chan:2021.cosmic.ray.vertical.balance,ponnada:2023.synch.signatures.of.cr.transport.models.fire,ruszkowski.pfrommer:cr.review.broad.cr.physics,martin.alvarez:radiation.crs.galsim.similar.conclusions.fire,weber:2025.cr.thermal.instab.cgm.fx.dept.transport.like.butsky.study}.

But despite this, CRs have been largely ignored as the source of the extreme excitation observed in SCCs in previous literature. This is because (as we will re-derive below) if one makes the traditional assumption that all of the observed X-ray emission from within the SCC center is thermal cooling emission from hot (keV), volume-filling gas, then one is forced to predict a much lower flux of low-energy CRs and so instead the ionization/excitation must be primarily from the thermal $\sim$\,keV electrons \citep{sanders:2007.perseus.profiles.claimed.hardxr.cr.vs.thermal,ferland:2008.molecular.emission.in.cooling.flow.filaments.shielding.excitation.models}. Because of their limited penetrating power and other concerns we demonstrate, this in turn would imply that the cold-phase emission observed comes entirely from an incredibly thin, highly disequilibrium skin depth layer, with extremely strong magnetic fields of very particular geometry and enormous mass-exchange rates between molecular and hot phases (see e.g.\ \citealt{ferland:2008.molecular.emission.in.cooling.flow.filaments.shielding.excitation.models,ferland:2009.particle.ionization.needed.for.molecular.line.emission.in.cc.perseus,canning:2016.Halpha.CII.OI.CO.modeling.excitation.line.ratios.skin.depths.extreme.excitation.cold.atomic.gas,pan:2020.merging.group.halpha.excitation.blob.properties,rose:2020.hydra.A.molecular.absorption.modeling.skins.small.clouds}). 

\citet[][henceforth \paperone]{hopkins:2025.cr.ic.clusters.ideapaper} proposed and explored an alternative scenario. They noted that many puzzles in SCCs, including the CF problem itself, their apparent quasi-universal density/temperature/entropy/pressure profiles, and the tight correlations between AGN and apparent X-ray cooling properties, could be explained by ``ancient'' CR halos (ACRHs) accelerated in/around the BCG and streaming through the ICM. Because it requires $\sim$\,Gyr for CRs to reach tens of kpc from the central source, the high-energy CRs are strongly affected by losses while low-energy (sub-GeV) CRs persist, so the CR spectrum becomes soft and strongly curved (non-power-law). This means that CRs inverse Compton (IC) scatter CMB photons to $\sim$\,keV X-ray energies with a spectrum that is indistinguishable from continuum thermal emission \citep{hopkins:2025.crs.inverse.compton.cgm.explain.erosita.soft.xray.halos}, producing surface brightness (SB) profile very similar to those observed in SCCs \citep[][\papertwo]{hopkins:2025.cr.ic.clusters.detailedobs}.
These models provide an immediate explanation for the observed correlations between AGN/jet/cavity and apparent X-ray cooling properties (they reflect the same lepton source) and CF problem (the apparent SCC luminosity is boosted by CR-IC relative to the true cooling rate). 
In \citet[][\paperthree]{hopkins:2025.cr.ic.perseus}, we applied these models to Perseus (and in \citealt{hopkins:2026.cr.ic.virgo.m87.weak.cool.core.case.study.faraday.rm.radio.hardxr.imply.strong.cr.pressure} to Virgo), showing they could simultaneously explain the soft and hard X-ray spectra, diffuse $\gamma$-ray limits, and radio ``minihalo'' properties (i.e.\ spectra from $10^{6}-10^{26}\,$Hz) at radii spanning $\sim 1$\,kpc to $\sim 100\,$kpc (with the CRs becoming unimportant except for low-frequency radio, owing to losses and dilution, outside the SCC radius at $\gg 100\,$kpc). Returning to the Crab analogy, this leaves the above argument about ionization (which depends primarily on \textit{low-energy} CRs) unaffected, but would explain why X-ray and high-energy searches did not recognize the CR emission: they were looking for Crab-like high-energy radiation, but the vastly-longer propagation times for CRs to reach $\sim 100\,$kpc in the ICM (versus $\sim 1\,$pc in a PWN) mean the high-energy CRs are much more strongly suppressed by losses. 

\begin{figure*}
	\centering
	\includegraphics[width=0.99\textwidth]{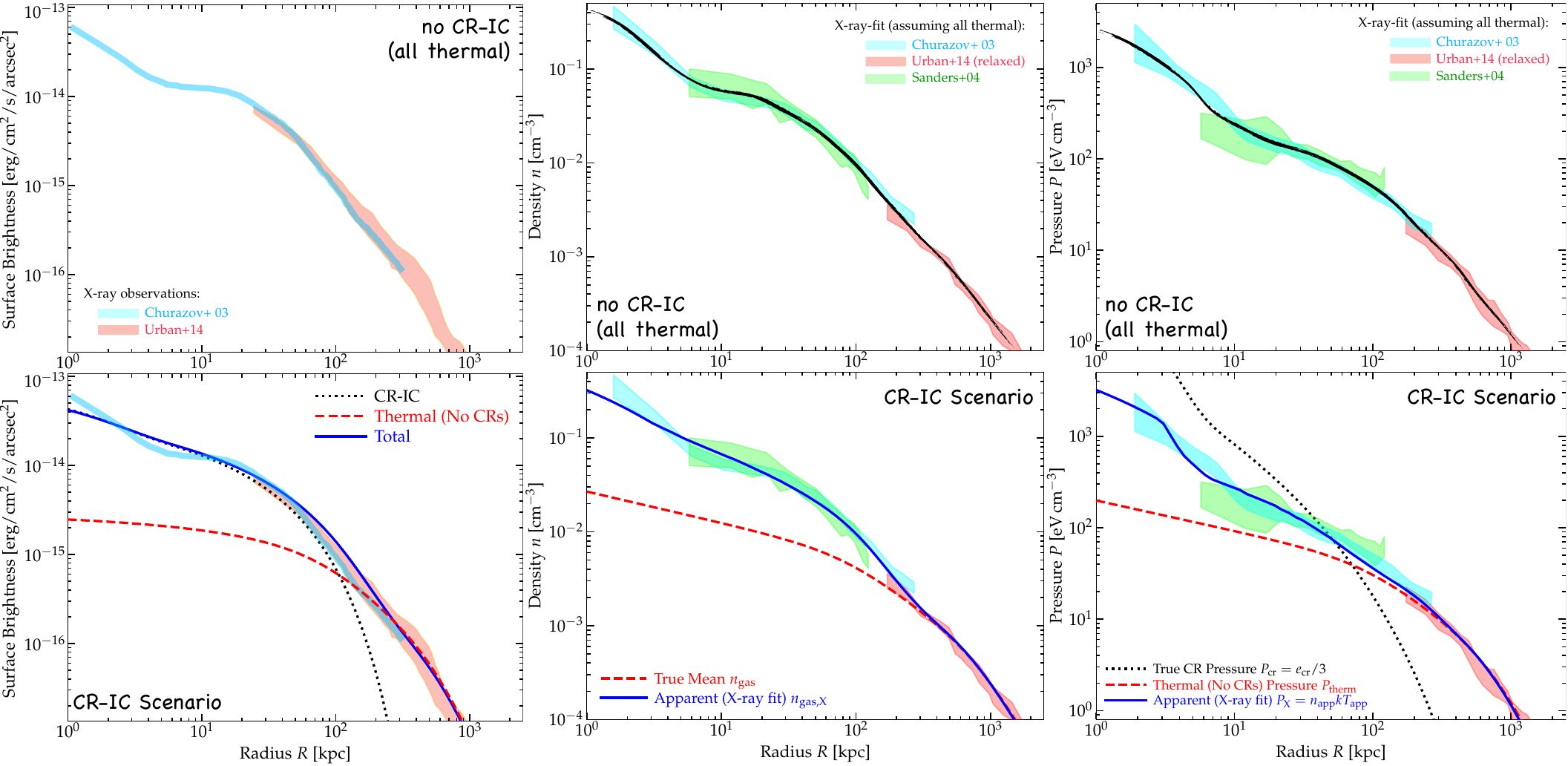}
	\vspace{-0.15cm}
	\caption{Reference Perseus-like models adopted in this paper (\S~\ref{sec:models}), bracketing two extremes.
	We show Perseus soft X-ray observed surface brightness (SB; \textit{left}) vs.\ projected radius, and inferred/fit volume-fitting gas density $n_{X}$ (\textit{center}) and pressure $P_{X} \equiv n_{X} k_{B} T_{X}$ (\textit{right}) versus 3d (deprojected) radius $R$, from \textit{assuming} the soft X-rays are purely thermal (\textit{shaded}; \citealt{churazov:2003.perseus.profiles,sanders:2004.perseus.profiles,urban:2014.azimuthally.resolved.perseus.profiles}). 
	\textit{Top:} Assumed gas density $n_{\rm gas} \rightarrow n_{X}$ and pressure/temperature $P_{\rm gas} = n_{\rm gas} k_{B} T_{\rm gas} \rightarrow n_{X} k_{B} T_{X}$ in a traditional ``no CR-IC'' model, i.e.\ assuming the emission only thermal and taking the X-ray $n_{X}$, $T_{X}$ at face-value. 
	The high central densities equate to the usual cooling-flow (CF) problem, with a predicted cooling rate $\dot{M}_{{\rm cool},X} \sim 1000\,{\rm M_{\odot}\,yr^{-1}}$ (much larger than observed cooling) in the core.
	\textit{Bottom:} True gas thermodynamic properties $n_{\rm gas}$, $P_{\rm gas}$ in the fiducial CR-IC model of Perseus \paperthree\ (matched to multiwavelength radio-X-ray-$\gamma$-ray data). The true thermal SB is lower in the core, corresponding to a weak ``true'' CC with $\dot{M}_{{\rm cool}} \sim 10\,{\rm M_{\odot}\,yr^{-1}}$ (similar to observed cooling) in the core, with the deficit made up by CR-IC from leptons accelerated around NGC 1275.
	This leads to an ``apparent'' much larger $n_{X}$ and $P_{X}$ in X-rays, matching that observed. 
	In these models diffuse CR pressure dominates over thermal interior to the SCC radius ($\lesssim 50-80\,$kpc). 
	\label{fig:rho.p}}
\end{figure*} 

In this paper, we therefore consider the implications of these two interpretations of the X-ray data: (1) thermal emission (``no CR-IC''), or (2) an ACRH (``CR-IC''), for the multi-phase properties of cooler gas within the SCC radius. \S~\ref{sec:models} outlines both the thermal (\S~\ref{sec:models:thermal}) and ACRH (\S~\ref{sec:models:cr}) model assumptions and their key physical differences (\S~\ref{sec:models:diffs}). \S~\ref{sec:ion} then calculates their implications for ionization within the SCC: examining how the thermal vs.\ CR particles differ in their ionization/excitation (\S~\ref{sec:ion.how}), the allowed range of equilibrium gas densities for partially-atomic phases (\S~\ref{sec:atomic.allowed}), and predictions for the ionization structure as a function of depth in ionized/atomic/molecular phases (\S~\ref{sec:thermal.ion}). In \S~\ref{sec:phases} we consider the broader thermo-chemo-dynamical states and quasi-equilibria of the multi-phase gas and which phases are allowed or expected as a result of different heating/cooling/ionization processes, in the thermal (\S~\ref{sec:phases:thermal}) and ACRH (\S~\ref{sec:phases:cr}) models. We conclude in \S~\ref{sec:conclusions}.

\section{The Models}
\label{sec:models}

For our modeling, we will consider a fiducial, Perseus-like massive SCC cluster. We assume a spherically-symmetric system in global steady-state, with a total cluster mass $10^{15}\,M_{\odot}$ and potential given by the Perseus mass model in \paperthree\ (fit to stellar+gas+satellite dynamics and weak lensing). We need to know the diffuse gas properties, for which we will consider two different extremes.

\subsection{No CR-IC (Thermal-Dominated) Model}
\label{sec:models:thermal}

The vast majority of historical modeling of CCs assumes (almost) all the X-ray emission is thermal, and fits to standard XSPEC/APEC/MEKAL-type models to infer a volume-averaged diffuse (X-ray emitting) gas density and temperature $n(r)$, $T(r)$, as shown in Fig.~\ref{fig:rho.p}. In our ``no CR-IC'' model we simply take these at face value, specifically adopting the fits from \paperthree\ to the compiled observations of Perseus from \citet{schmidt:2002.perseus.core.metallicity.temperature.maps,churazov:2003.perseus.profiles,sanders:2004.perseus.profiles,sanders:2007.perseus.profiles.claimed.hardxr.cr.vs.thermal,werner:2013.perseus.metal.profile,matsushita:2013.perseus.metal.profile.to.rvir,urban:2014.azimuthally.resolved.perseus.profiles,zhu:2021.perseus.profiles.outskirts.virial.shock}, for the sake of having a specific reference profile (but many authors have shown this is typical of the larger SCC population; e.g.\ \citealt{vikhlinin:2009.cluster.profiles.compilation,mcdonald:2013.cluster.gas.profiles,sanders:2018.cluster.density.entropy.temperature.profiles.redshift.samples,ghirardini:2019.cluster.profiles.compilation.universal.fits,pratt:2022.cluster.density.profiles.also.need.to.excise.cores.to.get.clean.lx.t.mass.relations,sayers:2023.cluster.pressure.profile.mass.redshift.dependence}).

In this model, we will specifically consider the case with a weak (LISM-level) CR background. This is not necessarily true of course (hence our CR-IC model), but it  is what has been historically assumed in many of these thermal models. And regardless of the details, if the CR background is much weaker than the CR-IC/ACRH model, it has little effect on the state of the dense gas -- so this is effectively identical to any other model where CRs contribute negligibly to X-rays. It may be possible in principle to find a model which is thermal dominated but with a much larger CR contribution ``just below'' the point where they become significant for CR-IC or CR pressure and therefore still do much of the work for ionization etc., at just a specific range of radii, but this would require some significant fine-tuning at each cluster-centric radius.

\subsection{CR-Dominated (ACRH) Model}
\label{sec:models:cr}

Alternatively, \paperone-\papertwo\ showed that most of the bolometric continuum soft X-ray emission could come from CR-IC from a low-energy ACRH. In \paperthree, specific models were constructed for Perseus. We adopt these here. These solve the spherically-symmetric advection-diffusion equation for CRs with all known loss terms,\footnote{Computed, along with the associated gas thermal heating rates, following \citealt{1965AnAp...28..171G,blumenthal:1970.cr.loss.processes.leptons.dilute.gases,1972Phy....60..145G,rybicki.lightman:1979.book,Mann94} as compiled in \citealt{hopkins:cr.multibin.mw.comparison,hopkins:cr.spectra.accurate.integration}.} assuming the observed leptonic injection at $\sim 10^{45}\,{\rm erg\,s^{-1}}$ from NGC 1275 \citep[e.g.][]{tavecchio:2014.jet.leptonic.luminosity.ngc.1275.2e45,hodgson:2021.perseus.jet.minimum.kinetic.luminosity.gamma.rays}, and calculate the full emission spectrum including both CRs and different background gas density and temperature and magnetic field profiles. \paperthree\ shows that these models reproduce the full observed X-ray spectra including the X-ray surface brightness, inferred or apparent``thermal-emission-best-fit'' density/temperature/pressure/entropy/cooling time/metallicity/cooling luminosity/cooling mass deposition/jet cavity work profiles (e.g.\ ROSAT/XMM/Chandra/Suzaku and similar measurements), the extended/diffuse hard X-ray spectra up to $>100\,$keV at both small and large radii observed by NuSTAR/Hitomi/SWIFT-BAT, and are consistent with (lying well below) the $\gamma$-ray spectra observed by Fermi/EGRET/MAGIC/VERITAS/SHALON, while also reproducing the observed radio ``mini-halo'' and ``giant-halo'' properties (spectrum and radial intensity profile) at frequencies from $\sim 10\,$MHz through $\sim 3\,$GHz from LOFAR/VLA/GBT/etc., and all known constraints on the cluster magnetic field (from rotation measures, radio+X-ray data, non-thermal pressure constraints) and SZ data (Planck/ACT/SPT/Bolocam), as well as independent optical/UV metallicity measurements of the gas and stars at $\lesssim 30\,$kpc, and mass/potential models of the cluster from gas rotation, stellar kinematics, satellite kinematics, and weak lensing. Several model variants are shown in \paperthree, which varied the detailed assumptions about injection luminosity/spectrum/acceleration region size, background gas magnetic field/density/temperature profiles, and CR diffusion/streaming coefficients, and all reproduce this same set of constraints.

Here, we simply take these as a representative model, but note the various observations to emphasize the model is completely plausible and not ruled out by any of those constraints. Our real interest is simply in what the multi-phase gas properties predicted inside the SCC will be, for which this provides a useful and plausible ``starting point.''

\subsection{Key Differences Between the Thermal (No CR-IC) vs.\ ACRH (CR-IC) Model}
\label{sec:models:diffs}

Fig.~\ref{fig:rho.p} highlights the key physical differences in the background of the two models, for our focus on multi-phase cooler gas. We summarize the key differences and some of their qualitative consequences here, before discussing details below. Everything we will say applies \textit{interior} to the SCC radius, i.e.\ at $\lesssim 100\,$kpc -- mostly $\lesssim 30-50\,$kpc where we focus our comparisons. At larger radii, the CR density drops off (owing to dilution and losses as CRs propagate), and the two models become effectively identical, but there is no large reservoir of cold gas at these radii (outside of satellites and their own debris). 

In the CR-IC model, as compared to the thermal-only (no CR-IC) model:
\begin{enumerate}

\item The CR energy ($e_{\rm cr}$) and therefore number density ($n_{\rm cr} \sim d e_{\rm cr}/d E_{\rm cr}$ in terms of an individual CR energy $E_{\rm cr}$) are (necessarily) much larger, so the CR ionization rate $\xi_{\rm cr}$ will be much higher.

\item CRs dominate the total pressure ($P_{\rm cr} \sim e_{\rm cr}/3$ versus $P_{\rm thermal} \sim n_{\rm gas} k_{B} T_{\rm gas}$ or $P_{B} \sim B^{2}/8\pi$) inside $R \lesssim 50-80\,$kpc, which means that gas will not, generically, be in local thermal pressure equilibrium ($n_{1}\,k T_{1} \ne n_{2} k T_{2}$; as shown in \citealt{Rusz17,Buts18,ji:fire.cr.cgm,ji:20.virial.shocks.suppressed.cr.dominated.halos,su:turb.crs.quench,su:2021.agn.jet.params.vs.quenching,chan:2021.cosmic.ray.vertical.balance,ponnada:2023.fire.synchrotron.profiles,ruszkowski.pfrommer:cr.review.broad.cr.physics,ramesh:2024.tng.plus.our.subgrid.crs.very.strong.fb.fx,martin.alvarez:radiation.crs.galsim.similar.conclusions.fire}), and a wide range of different gas temperatures ($T_{\rm gas}$) and densities ($n_{\rm gas}$) can co-exist and even be co-spatial, supported by the CR pressure \citep{butsky:2020.cr.fx.thermal.instab.cgm,hopkins:cr.mhd.fire2,huang:2022.cr.mediated.thermal.instability,weber:2025.cr.thermal.instab.cgm.fx.dept.transport.like.butsky.study}. 

\item CR heating rates for the gas (for all processes that thermalize, but dominated by Coulomb heating in ionized gas, which scales $\propto n_{\rm cr} n_{e}$) can be non-negligible (given the much larger $e_{\rm CR}$), and maintain some phases in quasi-stable equilibrium (heating $\sim$ cooling; \citealt{ensslin:1997.cr.heating,ensslin:2011.cr.transport.clusters,Wien13,wiener:cr.supersonic.streaming.deriv,su:turb.crs.quench,su:2021.agn.jet.params.vs.quenching,su:2023.jet.quenching.criteria.vs.halo.mass.fire,su:2025.crs.at.shock.fronts.from.jets.injection,brugaletta:2024.cr.sims.ionization.heating.important.in.some.dwarfs}). 

\item Where CR pressure dominates, buoyancy dominates the inflow/outflow dynamics, driving subsonic motions \citep{Ipav75,Brei91,Ever08,Dorf12,uhlig:2012.cosmic.ray.streaming.winds,hanasz:2013.cosmic.ray.winds,booth:2013.cr.wind.early.idealized.disk.sims,Pakm16,Rusz17,wiener:2017.cr.streaming.winds,zweibel:cr.feedback.review,Mao18:cr.winds.uplift.from.pressure,holguin:2019.cr.streaming.turb.damping.cr.galactic.winds,girichidis:2021.cr.transport.w.spectral.reconnection.hack,quataert:2021.cr.outflows.diffusion.staircase,thomas:2022.self-confinement.non.eqm.dynamics}. In a CR-pressure-dominated halo, the buoyancy criterion is modified and is essentially determined by gas density, whereas in a thermal-pressure-dominated halo, it is determined by gas temperature \citep{hopkins:2020.cr.outflows.to.mpc.scales,quataert:2022.isothermal.streaming.wind.analytic.cr.wind.models,sike:2024.cr.winds.pfrommer.model.launch.warm.gas}.

\item Because CR-IC contributes significantly to the soft X-ray emission ($L_{X,\,{\rm cool}} \sim L_{\rm IC}$), the true diffuse gas density $n_{\rm gas}$ is lower than would otherwise be inferred (``$n_{X}$'') from the X-ray continuum luminosity (\papertwo-\paperthree; in the thermal case, the X-ray emissivity scales $\propto n^{2}$). This means there is less ionization and thermal pressure from the hot gas, and cold phases are more easily shielded from the hot gas.

\item The lower true thermal emission (lower gas density $n_{\rm gas}$) plus CR heating means there is no ``cooling flow problem.'' The apparent strong cooling and subsequent tension between a large ``apparent'' cooling rate $\sim 1000\,{\rm M_{\odot}\,yr^{-1}}$ and lower observed cooling rates owes to CR-IC boosting the apparent cooling emission.

\end{enumerate}

\section{Ionization and Neutral Gas States}
\label{sec:ion}

We now explore the consequences of the models in \S~\ref{sec:models} and their differences (\S~\ref{sec:models:diffs}) for ionization and allowed states of neutral gas in SCCs.

\begin{figure}
	\centering
	\includegraphics[width=0.98\columnwidth]{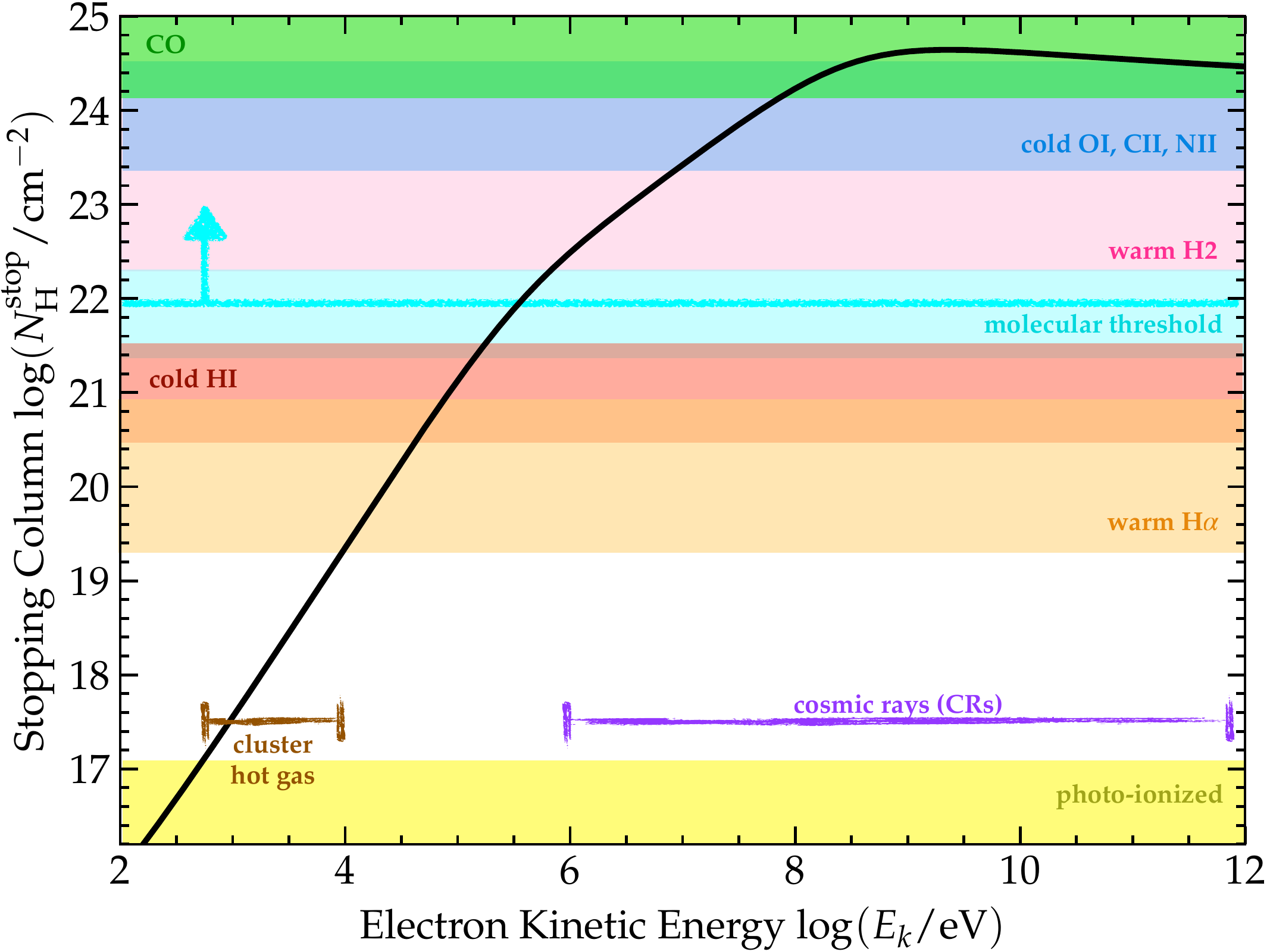}
	\caption{Stopping column $N_{H}^{\rm stop}$ (\S~\ref{sec:ion.how}) -- i.e.\ the column density of neutral gas through which a given electron (or positron, with initial kinetic energy $E_{k}$ labeled) can penetrate before its energy decreases exponentially. We show typical observed neutral column densities of different phases of gas in SCCs, at radii $\sim 10-30\,$kpc from the BCG. We also label the range of initial electron energies that correspond to the cluster thermal (``hot gas'') electrons ($\sim 1-10$\,keV), and to CRs (accelerated in the radio galaxy/BCG and driving the observed synchrotron halos and CR-IC X-rays; $\sim$\,MeV-TeV but mostly $\sim 0.1-1\,$GeV). As expected $N_{H}^{\rm stop}$ increases with $E_{k}$: higher-energy electrons move faster, ionize less-rapidly, and have more energy to lose, until a plateau above GeV owing to bremsstrahlung losses. Thermal electrons can only reach columns $\lesssim 10^{18}\,{\rm cm^{-2}}$, while CRs are able to excite and ionize gas to depths $\sim 10^{25}\,{\rm cm^{-2}}$. 
	\label{fig:ion.pdepth}}
\end{figure} 

\subsection{How Different Particles Ionize}
\label{sec:ion.how}

Consider some (at least initially) mostly-neutral gas in the CGM, which is sufficiently cold ($\lesssim 10^{4}-10^{5}\,$K) and/or tenuous that it does not collisionally ionize itself. We'll consider below how such get ``gets there'' in the first place: for now we simply ask what would dominate the ionization of said gas.

At very low column densities in the CGM/IGM, photo-ionization usually dominates ionization owing to the large photon number density, and photo-dissociation prevents any appreciable molecular gas from being present. But H ionization (we will return to photo-dissociation and excitation) is shielded easily above column densities $N_{H} \gtrsim 10^{17}\,{\rm cm^{-2}}$ \citep[e.g.][]{tielens.hollenbach:1985.basic.pdr,vandishoeck:1988.photodissociation.in.gmcs}. Some very hard X-ray photons can penetrate to much deeper depths but their ionization efficiency is very low and there are relatively few of them,\footnote{For example, the classic X-ray-dominated photodissociation region (XDR) models in e.g.\ \citealt{maloney:1996.xdr.models} assume an X-ray intensity a factor $\sim 10^{6}$ larger and a particle ionization rate $\sim 10^{6}$ times smaller than in the CC regions we model, with a much harder (flat) X-ray spectrum. Given the observed X-ray surface brightness and spectra of Perseus at $\sim 20-50\,$kpc \citep[e.g.][]{churazov:2003.perseus.profiles} convolved with standard cross-sections for pure neutral gas \citep{morrison.mccammon.83:photoelectric.absorption} at the observed abundance, with the secondary ionization rates adopted here, this predicts the (un-attenuated) hard ($\sim 5-100\,$keV) X-ray photo-ionization rate in the neutral gas for H+He, C, and O atomic and molecular phases should be $\ll 10^{-18}\,{\rm s^{-1}}$ (more like $\sim 10^{-20}\,{\rm s^{-1}}$ for H$_{2}$), well below even the minimum (LISM-like) CR ionization rates we consider.} so in both the thermal and ACRH models their contribution at larger columns should be small compared to particle ionization \cite{wolfire:1995.neutral.ism.phases,hollenbach.tielens:1999.pdr.review,tielens:2005.book,draine:ism.book}, and moreover an X-ray (or FUV)-dominated ionization region  is strongly ruled-out by the observed molecular line ratios and excitation \citep{ferland:2008.molecular.emission.in.cooling.flow.filaments.shielding.excitation.models,ferland:2009.particle.ionization.needed.for.molecular.line.emission.in.cc.perseus,canning:2016.Halpha.CII.OI.CO.modeling.excitation.line.ratios.skin.depths.extreme.excitation.cold.atomic.gas,rhea:2025.ngc1275.not.photoionized.filaments}. 

So in either the thermal or ACRH models from \S~\ref{sec:models}, at deeper depths (larger columns $N_{H}$), the main source of ionization is particles, primarily electrons (in the thermal case because of their mobility, in the ACRH case because we assume leptonic jets), either thermal ($\sim$\,keV) or relativistic (CR). In either case these have very high energies compared to the ionization potentials of the atomic or molecular species of interest ($\sim 10\,$eV), so the ionization cross section and ionization/excitation properties (e.g.\ relative excitation of different lines or ionization of different species) -- essentially, how an ionization ``appears'' to an atom or molecule -- are only weakly (logarithmically) dependent on the particle energy spectrum \citep[][and references below]{blumenthal:1970.cr.loss.processes.leptons.dilute.gases,1972Phy....60..145G,rybicki.lightman:1979.book}. However, keV and GeV particles differ radically in their penetrating power/stopping columns: a keV electron is moving more slowly, has a higher cross-section to absorption, and can only ionize a few dozen neutral particles before losing most of its energy, while a GeV CR is moving faster, has a lower cross-section, and can ionize $\sim 10^{8}$ neutrals. 

More rigorously, Fig.~\ref{fig:ion.pdepth} calculates the column of neutral gas electrons will traverse before being strongly attenuated. We follow standard practice in ISM chemical models and assume a population of $e^{-}$ with initial kinetic energy $E_{k}$ incident on a plane-parallel slab of constant density so $N_{H} \propto x$ along the depth direction $x$, and calculate the $e^{-}$ loss rates according to the full extended Bethe-Bloche formula (accounting for relativistic and non-relativistic effects) in \citet{ginzburg:1979.book}, plus bremsstrahlung losses \citep[relevant at $\gtrsim$\,GeV energies][]{blumenthal:1970.cr.loss.processes.leptons.dilute.gases}. We assume the gyro radius of the $e^{-}$ is small compared to the global size of the slab (even $\sim$\,GeV CRs have gyro radii $\sim 0.1\,{\rm au}\,B_{\rm \mu G}^{-1}$ in the ICM), that the initial pitch-angle distribution of the $e^{-}$ in the ``bath'' incident on the slab is close to isotropic, and that the magnetic fields are isotropically tangled (as in most transport models that do not follow field dynamics; see \citealt{galprop:1997.positron.electron,strong:2001.galprop,maurin:2002.cr.modeling.usine.need.galaxy.model.with.global.features,evoli:dragon2.cr.prop}), and that the scattering rate from gyro-resonant fluctuations in the magnetic field is suppressed by ion-neutral damping as expected \citep{volk.mckenzie.1981,farber:decoupled.crs.in.neutral.gas,padovani:2009.cr.ionization.gmc.rates.model.w.alt.sources,papadopoulos:2011.ecrdrs,lazarian:2016.cr.wave.damping,zweibel:cr.feedback.review,bambic:2021.mhd.pic.transport.inhomogeneous.ionization.effective.confinement.very.different.from.length.corr.of.turb.much.similar.to.cr.fluid.dynamics.models,plotnikov:2021.cr.mhd.pic.sims.streaming.ion.neutral.strong.damping.deconfines,sike:2024.cr.winds.pfrommer.model.launch.warm.gas,fitzaxen:2024.cr.transport.into.gmcs.suppressed.starforge} so the particles travel ``ballistically'' on gyro orbits (as in most standard models for CRs in the ISM in HI, GMCs, and circumstellar disks; see \citealt{padovani:2009.cr.ionization.gmc.rates.model.w.alt.sources,ivlev:2018.cr.penetration.envelopes.gmcs,phan:2018.cr.ionization.models.need.local.sources,silsbee:2019.diffusive.corrections.cr.transport.gmcs,fitzaxen:2021.cr.transport.cloud.cores.and.local.sources,owen:2023.cr.review.galaxies.feedback}\footnote{As discussed in the papers cited and especially e.g.\ \citealt{ivlev:2018.cr.penetration.envelopes.gmcs,phan:2018.cr.ionization.models.need.local.sources,silsbee:2019.diffusive.corrections.cr.transport.gmcs}, potential ``diffusive corrections'' to the CR propagation in molecular clouds, if present, are only believed to be important at columns $\ll 10^{22}\,{\rm cm^{-2}}$, so have no practical effect on our conclusions here, though they would slightly shift the quantitative predictions. However given their dependence on deeply uncertain CR microphysics even in LISM clouds (let alone the very different SCC conditions here), we will ignore them for now.}). We integrate along $x$ and at each point $x$ we calculate, from the evolved CR energy distribution, the ionization rate $\xi(x)$ according to the standard expressions from the references above, accounting for a logarithmic dependence of the secondary ionization rate on incident energy from \citet{ivlev:2021.cr.secondary.ionization.energy.dependence.model} (see also \citealt{usoskin:2024.cr.secondary.ionization.atmosphere.tables.yields}), and define the ``stopping column'' $N_{\rm H}^{\rm stop}$ as the column $N_{\rm H}(x)$ at which $\xi(x)$ falls to a fraction $1/e$ of its initial value in the slab $\xi(x=0)$. It is worth noting there is experimental data for this for most of the energy range in Fig.~\ref{fig:ion.pdepth}, confirming the validity of these expressions \citep[e.g.][]{chen:1985.cr.cross.sections.iron.ionization,rudd:1985.proton.collision.ionization.cross.sections,gregory:1986.experimental.ion.electron.impact.iron.cross.sections,donnelly:1999.iron.photoion.cross.sections,kovaltsov:2001.impact.ionization.cross.sections.iron,chung:2001.cr.electron.multiple.neon.ionization,montanari:2012.cr.ionization.rates.heavy.elements,montanari:2014.cr.ionization.electrons.heavy.elements,montanari:2017.ionization.cross.sections.e.p.beams,muller:2017.photoion.neon.cross.sections,hahn:2017.ne.multiple.ionization.from.cr.impacts}. We label in Fig.~\ref{fig:ion.pdepth} the various column densities estimated in SCC multi-phase gas (e.g.\ Perseus, Hydra) at $\sim 10-50\,$kpc from the BCG, compiled for different phases from \citet{conselice:2001.ngc.1275.perseus.halpha.emission.broad.properties,johnstone:2007.warm.h2.emission.in.clusters.ccs,mittal:2012.perseus.core.atomic.gas.dust.mass.cold.atomic.lines.to.25.kpc.densities.temperatures.ionization,canning:2016.Halpha.CII.OI.CO.modeling.excitation.line.ratios.skin.depths.extreme.excitation.cold.atomic.gas,vantyghem:2017.13co.detection.molecular.gas.clusters.direct.column.and.mass,rajpurohit:2025.ngc.5044.atomic.cold.HI.masses.columns.densities}. 

As expected, higher-energy electrons travel far further. $\sim 1-10\,$keV $e^{-}$ can only reach depths modestly larger than EUV photons, $\sim 10^{18}\,{\rm cm^{-2}}$, while CRs reach Compton-thick columns $\sim 10^{24-25}\,{\rm cm^{-2}}$ -- reaching all the observed column densities of interest -- before being attenuated. Briefly note the slope changes in $N_{\rm H}^{\rm stop}(E_{k})$ come from (1) the transition from the non-relativistic to relativistic regime at $\sim 500\,$keV, and (2) bremsstrahlung taking over as the dominant loss above $\gtrsim$\,GeV (which suppresses the continuous rise of $N_{\rm H}^{\rm stop}$).\footnote{We implicitly assume in a dense, neutral slab, these losses, which scale with gas density, will dominate over IC and synchrotron, which depend on the radiation field and magnetic fields in the slab (we do take these into account in the models further below). This is a reasonable approximation for the cold gas properties we consider below, but even if it were not, it would only influence the result in Fig.~\ref{fig:ion.pdepth} at the highest energies $\gtrsim 10\,$GeV, which contribute relatively little to the CR ionization anyways.} We note that these resemble the standard ``onion skin'' models canonically considered to be CR-ionization dominated in the ISM \citep{prasad:1980.ism.cloud.chemistry.pdr.models,tielens.hollenbach:1985.basic.pdr,vandishoeck:1986.gmcs.onion.models,hollenbach.tielens:1997.dense.pdrs.recombination.etc,hollenbach.tielens:1999.pdr.review}.

\begin{figure}
	\centering
	\includegraphics[width=0.98\columnwidth]{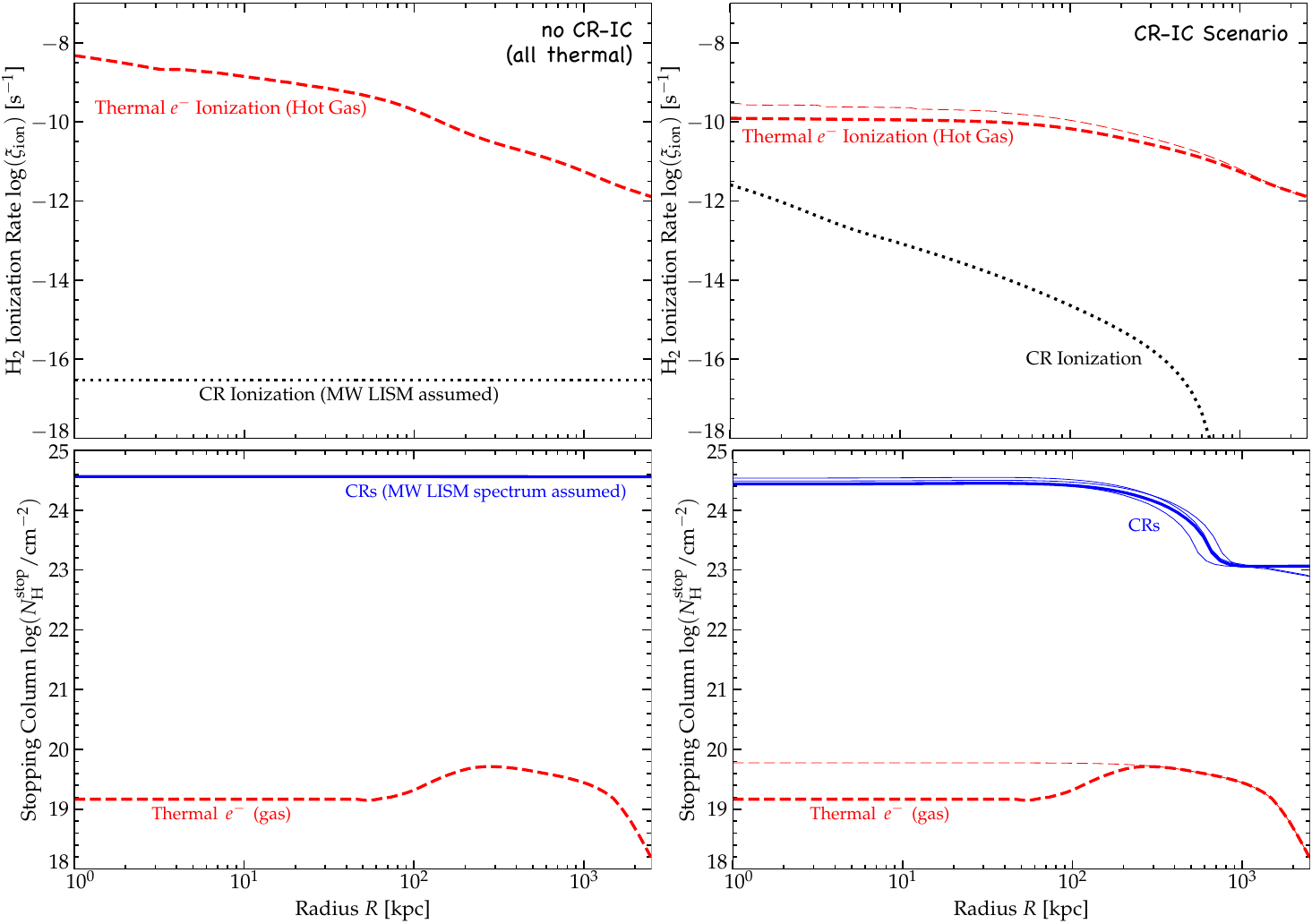}
	\vspace{-0.15cm}
	\caption{Total H$_{2}$ particle ionization rate $\zeta$ (defined as usual in PDR models) in \textit{unshielded} neutral gas (exposed to the full ``bath''; \textit{top}) and effective stopping column (as Fig.~\ref{fig:ion.pdepth}; \textit{bottom}), now integrating over the full particle incident particle energy spectrum (\S~\ref{sec:ion.how}) for thermal electrons (Maxwellian) and CRs at a given cluster-centric radius $R$ (cluster models from Fig.~\ref{fig:rho.p}).
	We compare the ``no CR-IC'' (thermal-only; \textit{left}) and CR-IC (ACRH; \textit{right}) model as shown. For the thermal-only model we still assume an LISM-like CR spectrum everywhere, as commonly adopted in CLOUDY models of observations. For the CR-IC model we compare (thin lines) the prediction for alternative assumptions about the inner temperature structure in the CR-IC dominated region. 
	The effective stopping columns for thermal $e^{-}$ and CRs are similar in both models, and only weakly dependent on radius or other assumptions. But the relative rates/contribution of the two processes, i.e.\ $\zeta_{\rm cr} / \zeta_{\rm thermal}$, can change by factors of $\sim 10^{6}$. 
	Thermal ionization produces an extremely large ionization rate where un-shielded, but cannot reach large columns. CR ionization, in the CR-IC model, still produces a lower ionization rate in completely un-shielded gas, but will produce much larger ionization rates in gas above column densities $\gtrsim 10^{19}\,{\rm cm^{-2}}$ ($N_{\rm H}^{\rm stop}$ for the thermal $e^{-}$). 
	\label{fig:ion.vsr}}
\end{figure} 

Fig.~\ref{fig:ion.vsr} shows the corresponding ``unattenuated'' ionization rates ($\xi(x=0)$, as defined above) and stopping columns $N_{\rm H}^{\rm stop}$, for thermal particles in the ICM and CRs, in both the thermal and ACRH models, as a function of cluster-centric radius $R$. For these, at each radius (for each particle type and model), we perform the exact same exercise as in Fig.~\ref{fig:ion.pdepth}, except that instead of assuming the incident $e^{-}$ have a single $E_{k}$, we take the spectrum of $E_{k}$ predicted for the model (so the ionization rates $\xi(x)$ at each $x$ are the integral over the entire spectrum, and $N_{\rm H}^{\rm stop}$ is an effective average over said incident spectrum). The incident CR spectrum is self-consistently predicted by the models in \paperthree, and discussed extensively therein (it follows from some injection spectrum subject to propagation/transport effects and Coulomb, ionization, bremsstrahlung, synchrotron, and IC losses along the way). The incident thermal gas spectrum is taken to be a Maxwellian at the temperature from Fig.~\ref{fig:rho.p}.

Unsurprisingly, the ionization rates decline with $R$, as both CR and gas densities decline, but the CR rate drops more precipitously at large radii as it is truncated by losses (mostly IC but Coulomb losses dominate at $\lesssim 0.1\,$GeV). The stopping columns are much more weakly dependent on $R$, however, as they broadly follow Fig.~\ref{fig:ion.pdepth}.

\begin{figure*}
	\centering
	\includegraphics[width=0.48\textwidth]{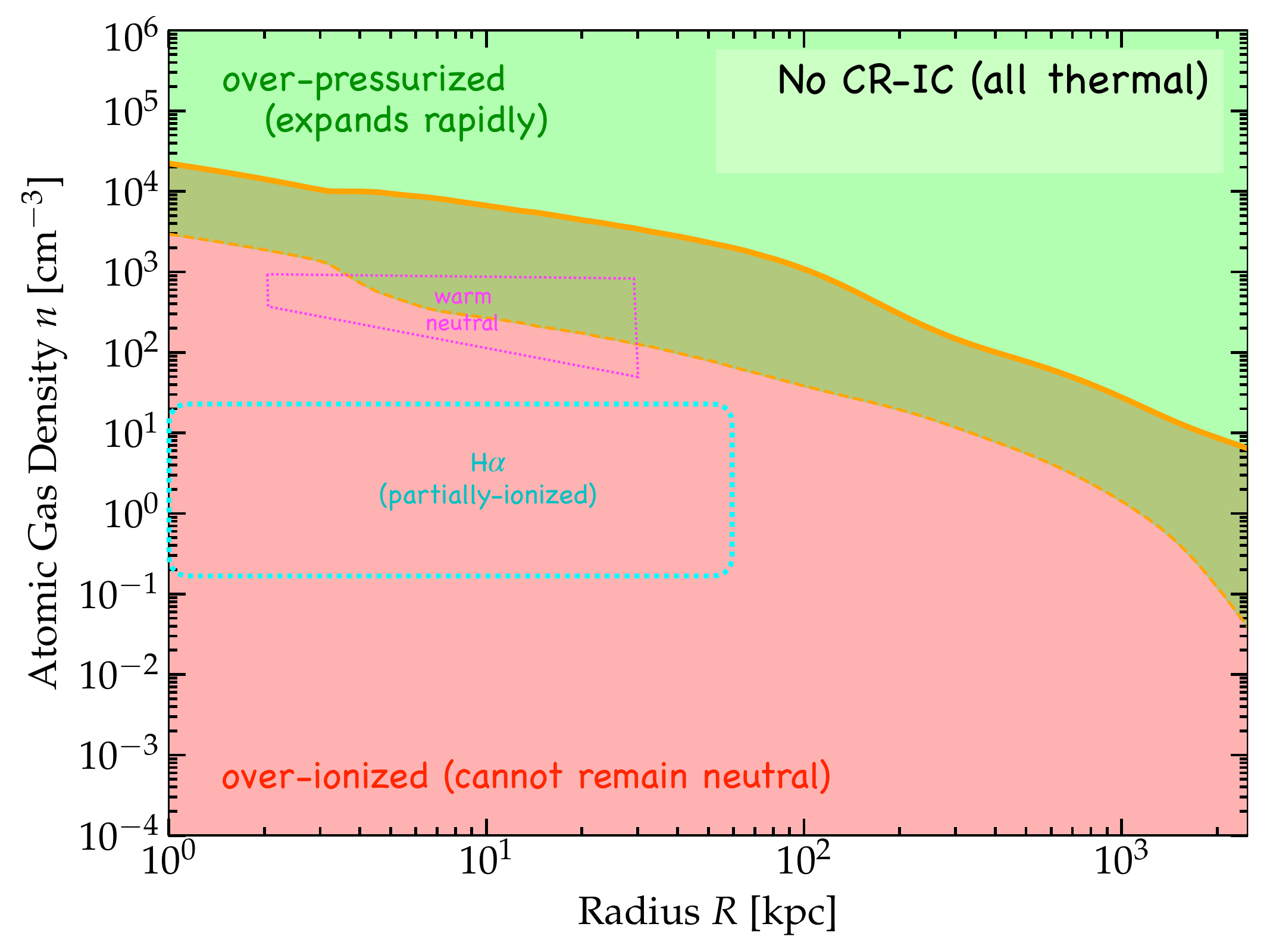}
	\includegraphics[width=0.48\textwidth]{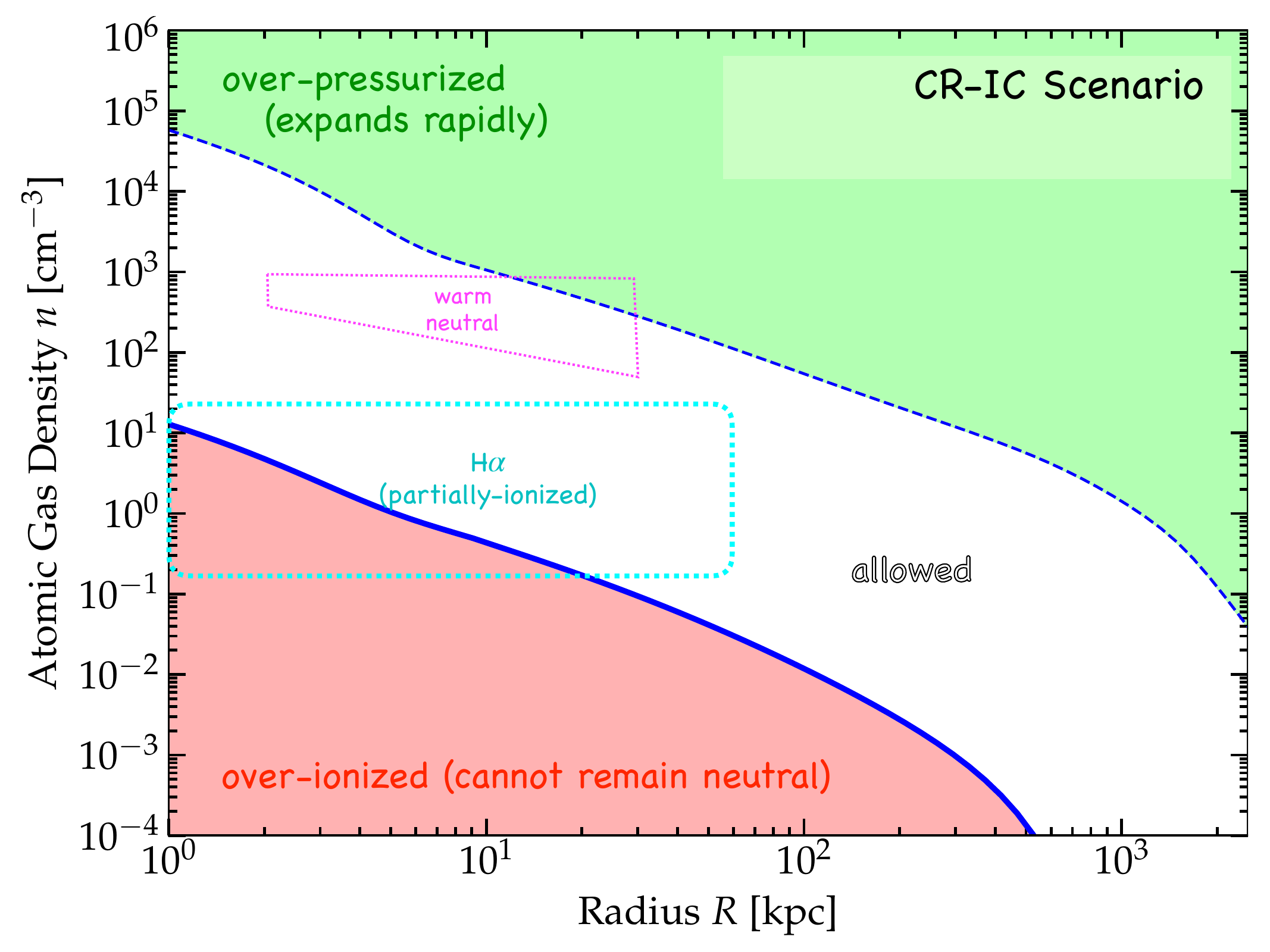}
	\vspace{-0.2cm}
	\caption{Observed and allowed warm ($\sim 10^{4}\,$K) partially-atomic gas phases (\S~\ref{sec:atomic.allowed}) in the ``no CR-IC'' (thermal-only; \textit{left}) and ``CR-IC'' (ACRH; \textit{right}) scenarios (Figs.~\ref{fig:rho.p}-\ref{fig:ion.vsr}) versus radius $R$. Observationally-inferred densities of warm neutral and H$\alpha$-emitting gas, and radii where they are observed, are labeled. From the models, gas with densities above the \textit{dashed} threshold (\textit{green}) would have $P_{\rm thermal} > P_{\rm tot} \equiv P_{\rm thermal,\,hot} + P_{\rm cr} + P_{\rm B}$ in the ambient hot gas, and be overpressurized. Gas with densities below the \textit{solid} threshold (\textit{red}) would be over-ionized (recombination rates too low compared to ionization rates to maintain any partially-atomic gas at the level measured). 
	In thermal-only models, there is no allowed range in-between, and observed warm neutral phases violate both conditions. Stabilizing them requires extreme magnetic fields (plasma $\beta \ll 1$, $B \gg 100\,{\rm \mu G}$ in the hot, confining phase -- much larger than the virial pressure of the cluster) which are also near-perfectly ``draped'' (to shield the cloud and prevent over-ionization). Alternatively the neutral gas could all be transient highly-out-of-equilibrium skin layers being ``dredged out'' of cold gas on timescales small compared to the ionization time ($\ll 100\,$yr). 
	In the CR-IC model these phases are stable and allowed/expected: CR pressure admits larger gas thermal pressures, while CR ionization alleviates the over-ionization problem.
	\label{fig:rho.allowed}}
\end{figure*}

\subsection{Allowed Atomic Gas Densities}
\label{sec:atomic.allowed}

Combining the information above, Fig.~\ref{fig:rho.allowed} shows allowed range of densities of the ``first neutral layer'' expected: warm neutral gas. There are two basic constraints on the density of warm ($T_{\rm atomic} \sim 10^{4}\,$K) atomic gas if it is in local equilibrium. First, it should not be strongly over-pressurized: given a background total pressure $P_{\rm tot} = P_{\rm therm,\,hot} + P_{\rm cr} + P_{\rm B}$ from hot gas, CRs, and magnetic fields (Fig.~\ref{fig:rho.p}), this sets a maximum $n_{\rm atomic}$ above which $P_{\rm atomic} \gg P_{\rm tot}$ (as we discuss below, $P_{\rm atomic}$ can be \textit{lower} than this easily if there is CR or magnetic pressure). Second, it must remain neutral, which requires a minimum $n_{\rm atomic}$ such that the recombination rate $\alpha(T)\,n_{\rm ion}^{2}$ will be able to offset the incident ionization $\zeta\,n_{\rm atomic}$ (Fig.~\ref{fig:ion.vsr}) with $n_{\rm ion} < n_{\rm atomic}$. We show these limits at each $R$, and compare the estimated density range of warm neutral and H$\alpha$ emitting (partionally-ionized warm gas) gas at their range of radii observed in SCCs \citep[see e.g.][]{conselice:2001.ngc.1275.perseus.halpha.emission.broad.properties,canning:2016.Halpha.CII.OI.CO.modeling.excitation.line.ratios.skin.depths.extreme.excitation.cold.atomic.gas,mittal:2012.perseus.core.atomic.gas.dust.mass.cold.atomic.lines.to.25.kpc.densities.temperatures.ionization,rajpurohit:2025.ngc.5044.atomic.cold.HI.masses.columns.densities}.

In the ACRH scenario, higher CR pressure means that maximum density is much larger, and lower ``incident'' ionization rates means the minimum density is lower. As such wide range of atomic or partially-atomic gas densities are allowed, including the observed range of densities and radii of warm neutral and H$\alpha$-emitting gas.

In the thermal scenario, at all radii, there are no allowed equilibrium warm atomic gas densities. The upper limit is difficult to move in this scenario unless one gives up the assumption of even quasi-local-steady-state (which we discuss further below), and/or invokes extremely strong magnetic fields as the dominant source of pressure. 

\subsubsection{Thermal Plus Strong Magnetic Field Models: Predictions and Tensions with Observations}
\label{sec:atomic.allowed.B}

As noted above, if one wishes to ``rescue'' the thermal-only models (in terms of explaining how the observed phases could exist at their observed densities and temperatures), without invoking entirely transient/highly-out-of-steady-state behaviors, then it is basically required to invoke a large magnetic pressure (e.g.\ $\langle |{\bf B}| \rangle \gg 100\,{\rm \mu G}$, $\beta \ll 1$, as argued for in this scenario by \citealt{ferland:2009.particle.ionization.needed.for.molecular.line.emission.in.cc.perseus,lim:2017.perseus.molecular.gas.particle.ionization.strong.magnetic.fields.skins.invoked} and others to explain the molecular observations). 

However, while this could resolve tension with the upper bounds (pressure equilibrium) in Fig.~\ref{fig:rho.allowed} (and explain why the atomic/molecular phases, discussed below, appear orders-of-magnitude discrepant from thermal pressure equilibrium with the hot phase),  it does not resolve the problem of the \textit{lower} bound (``over-ionization''). To simultaneously move the lower bound, it has been suggested that magnetic shielding/draping could strongly suppress the incoming particle flux. 
But this introduces three serious problems: 
(1) the draping must be nearly perfect: i.e.\ the perpendicular/turbulent component of the fields must be $\ll 1\%$ of the field along the edge of some contact discontinuity between ionized and atomic layers, in order to sufficiently suppress the ionization rates \citep[as noted in e.g.][and other references above]{ferland:2009.particle.ionization.needed.for.molecular.line.emission.in.cc.perseus,canning:2016.Halpha.CII.OI.CO.modeling.excitation.line.ratios.skin.depths.extreme.excitation.cold.atomic.gas,lim:2017.perseus.molecular.gas.particle.ionization.strong.magnetic.fields.skins.invoked,ruszkowski:2018.filament.heating.magnetic.waves.from.crs}. 
But (2) this is impossible to sustain with observed levels of turbulence and known interface instabilities, plus the required mixing of molecular material (discussed below) in this scenario, unless one again invokes incredibly strong magnetic fields with magnetic pressure larger than both the hot phase pressure ($\beta \lesssim 1$) and the turbulent ram pressure of the cold phases ($P_{\rm B} \gtrsim P_{\rm ram} \sim \rho\,v_{\rm turb}^{2}/2$; \citealt{parrish.2008:hbi.sims,parrish.2008:mti.sims,parrish:turbulence.w.conduction.regulates.cooling.flows,parrish.2012:anisotropic.viscosity.bouyancy.instability.effects,sharma.2010:thermal.anisotropic.conduction.instability.clusters,sharma.2012:thermal.instability.precipitation.coolingflows,komarov:heat.flux.suppression.ICM,squire:2016.alfvenic.perturbations.limits.anisotropy,yang:2023.radiative.turbulent.mixing.layers}). 
Finally (3) this would actually make the ``shielding depth'' in Figs.~\ref{fig:ion.pdepth}-\ref{fig:ion.vsr} much smaller -- effectively the ``draped'' $N_{H}^{\rm stop} \lesssim 10^{16}\,{\rm cm^{-2}}$ (or in the perfect-draping case, since ${\bf B}$ is by definition perpendicular to the propagation direction, the stopping depth is limited to single gyro-radius!). Thus by trying to alleviate this ``over-ionization'' problem, it makes much \textit{worse} the problem of how denser cold atomic and molecular phases could possibly be ionized/excited. 

Observations appear to already strongly rule-out the strong-$B$ hypothesis; $\beta \lesssim 1$ violates (by factors $\gtrsim 100$) typical upper limits on the magnetic field strengths from Faraday rotation, (de)polarization, inverse Compton+synchrotron, and kinetic/mass/potential constraints \citep{bicknell:1990.cluster.jet.rotation.measures.modeling.rm.with.high.b.comes.from.very.small.region.around.acceleration.region,taylor:2002.strong.B.in.clusters.from.synchrotron.rotation.measures.self,vogt:2003.cluster.B.faraday.high.values.in.emitting.regions.not.cluster.as.a.whole,govoni:2004.B.fields.galaxy.clusters.review,fusco:2004.coma.hardx.ic.detection.B.0pt1.microG,taylor:2006.perseus.central.RM.to.core.radio.emission,churazov:2008.virgo.mass.profile.kinematics.vs.xrays.as.measurement.of.nonthermal.pressure,ferrari:2008.radio.cluster.review.obs,wik:2011.swift.ic.hardx.upper.limits.clusters.b.lower.point1microg,whittingham:2024.cluster.Bfield.synch.measurements.biased.to.strongest.B.subregions,hopkins:2025.cr.ic.perseus,hopkins:2026.cr.ic.virgo.m87.weak.cool.core.case.study.faraday.rm.radio.hardxr.imply.strong.cr.pressure}. Quantitatively, $\beta\lesssim1$ in a negligible CR-IC model requires $B \gtrsim B_{\rm eq,\,X} \sim 200\,{\rm \mu G}\,(P_{X}/{\rm cm^{-3} keV})^{1/2} \sim 120\,{\rm \mu G}$ for the parameters of the observed dense gas at $\sim 30\,$kpc in Perseus-like clusters. This should be detectable by Zeeman splitting in atomic/molecular phases (not seen). 
It also implies a Faraday rotation measure RM (to e.g.\ background FRBs or the central source) of $\sim 10^{6}\,{\rm rad\,m^{-2}}$ through the X-ray emitting gas (if $B$ is strong in the hot/diffuse phase as argued in the papers above). This compares to typical upper limits $\lesssim 150\,{\rm rad\,m^{-2}}$ in CCs \citep{park:2019.m87.rms.detailed.modeling.huge.spatial.temporal.datasets.strong.upper.limits.outside.bondi.radius,connor:2023.frb.foreground.cluster.outskirts}. Even if the elevated $B$ is restricted to the cold phases only (and $B \sim B_{\rm diff} \sim {\rm \mu G}$ is orders-of-magnitude weaker in the hot gas, as the observations above imply), the RM through cold-phase sightlines should be $\gtrsim 10^{5}\,{\rm rad\,m^{-2}}\,(N_{\rm H,\,cold}/10^{24}\,{\rm cm^{-2}})$ (given the typical free electron fractions from the ionization measurements) -- that may not be detected yet (owing to the paucity of RM sightlines observed) but would be immediately testable with even a single measurement. More importantly if $B$ were elevated at that level just within the neutral/dense phases, then given some CR background producing observed synchrotron from the hot/diffuse medium (at $\sim 10-10^{4}$\,MHz), the synchrotron emissivity $\propto B^{2\,(1+\alpha)}$ (for synchrotron spectral index $\alpha \sim 1$) would be much higher in the neutral gas filaments, elevating their observed surface brightness relative to the volume-filling emission by a factor $\sim (B_{\rm eq,\,X}/B_{\rm diff})^{2\,(1+\alpha)}\,(\ell_{\rm cold}/R) \sim 10^{6}-10^{7}$ ($\ell_{\rm cold}$ the filament size; numbers take synchrotron and gas properties at $\sim 30\,$kpc in Perseus). This is many orders-of-magnitude larger than observed in high-resolution synchrotron maps (which show almost no correlation, and certainly not enhancement anywhere near this level, of synchrotron and atomic/molecular emissivity; see \citealt{vanweeren:2024.perseus.giant.radio.halo.filled.electrons.just.tiny.fraction.high.energy}).

\begin{figure*}
	\centering
	\includegraphics[width=0.48\textwidth]{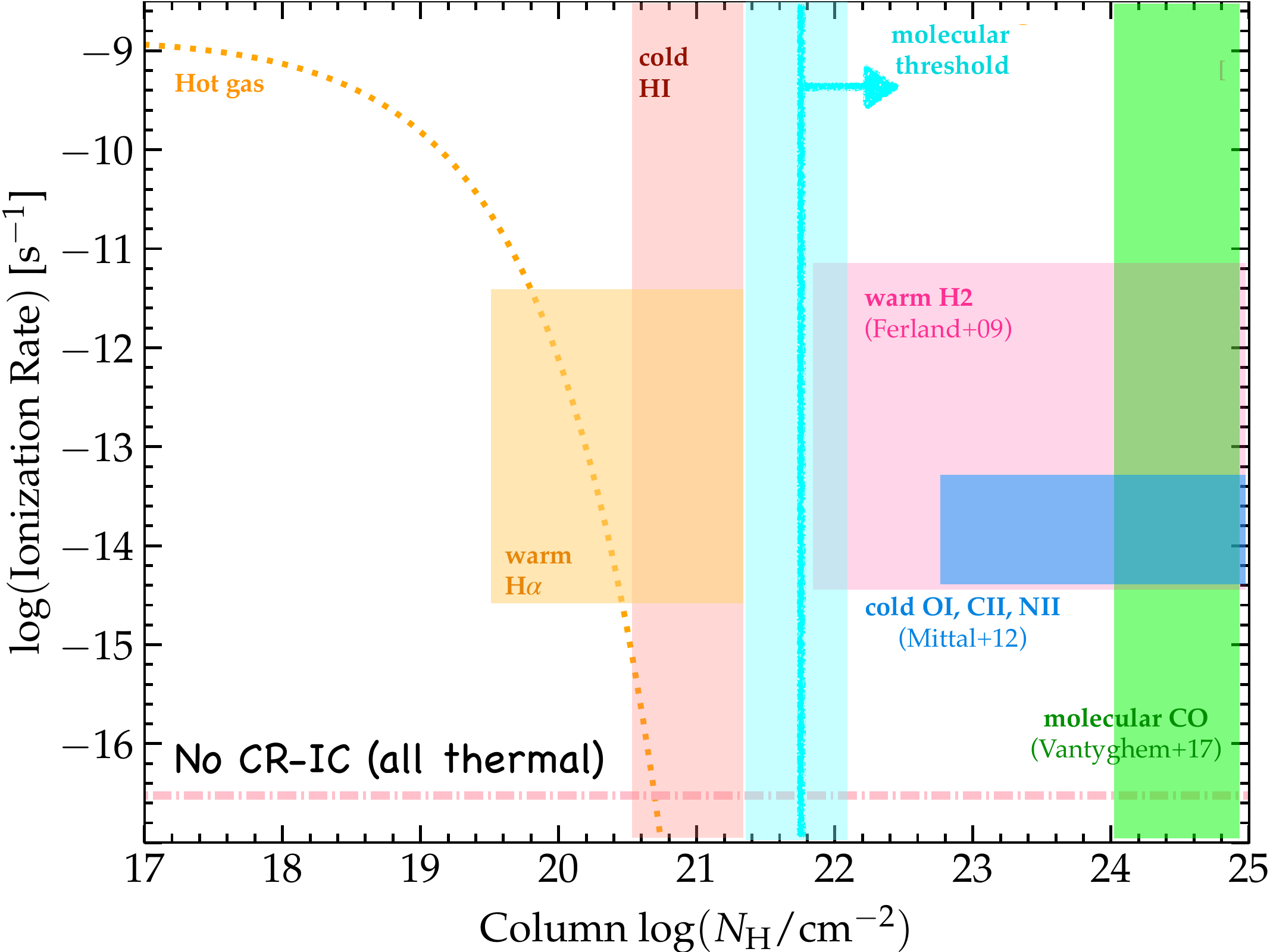}
	\includegraphics[width=0.48\textwidth]{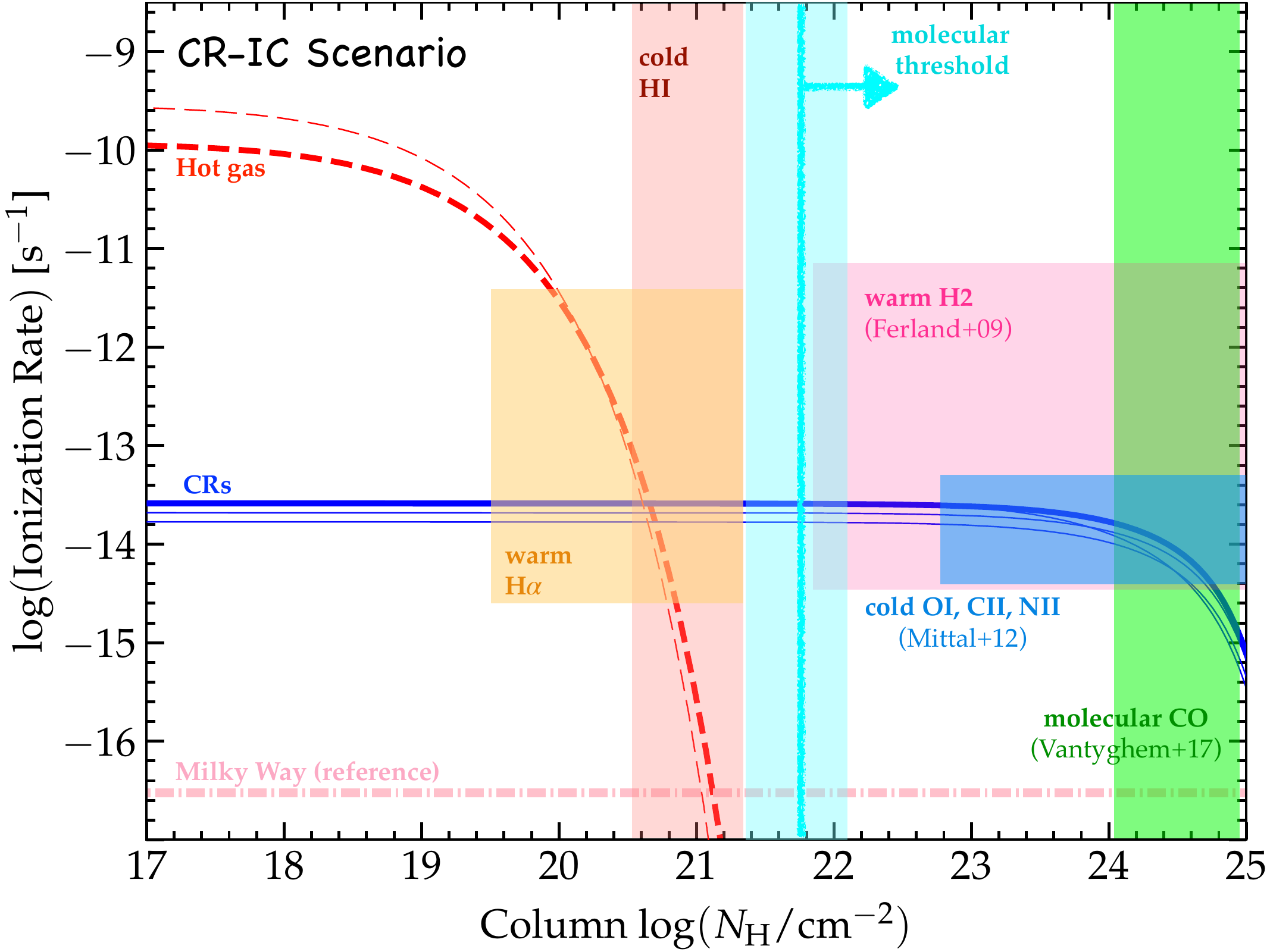}
	\vspace{-0.1cm}
	\caption{Ionization rate versus neutral column density (depth) in a cloud (\S~\ref{sec:thermal.ion}), at a reference radius $R=25\,$kpc, in the models in Figs.~\ref{fig:rho.p}-\ref{fig:rho.allowed}, for the no CR-IC (thermal-only; \textit{left}) and CR-IC (ACRH; \textit{right}) scenarios. We show the ionization from both thermal electrons (hot gas) and CRs, and observed phases with their best-measured ionization-rate and column density constraints where available (``molecular threshold'' is a minimum for molecular gas). 
	In both, thermal electrons dominate in un-shielded gas (owing to their much larger number) but are exponentially attenuated in the effective ``HII region'' (warm H$\alpha$, $N_{\rm H} \ll 10^{21}\,{\rm cm^{-2}}$). 
	In the thermal-only model there is simply no way to explain the observed ionization/excitation of the neutral atomic and molecular phases in any kind of steady-state, onion/PDR-type model. Absent strong CRs, the excited atomic and molecular gas (OI, CII, NII, H$_{2}$, CO, CN, C$_{2}$H, HCO, and other species) must form in deep columns and be transiently mixed back out to skin-depths $\ll 10^{21}\,{\rm cm^{-2}}$ where it is rapidly ionized but briefly (for $\sim 10-100\,$yr) passes through the correct excitation states, with an implied transfer rate between ionized and molecular phases of $\sim 1000\,{\rm M_{\odot}\,yr^{-1}}$, and cluster turbulent dissipation rates of $\sim 10^{57}\,{\rm erg\,s^{-1}}$ (\S~\ref{sec:ion:skins}). 
	In the CR-IC model the observed ionization is exactly what is expected for a standard PDR model, given the elevated low-energy ($\ll $\,GeV) CR densities predicted by explaining the SCC soft X-rays and steep-spectrum radio.
	Thin lines show alternative CR-IC models from \paperthree\ for contrast; for our purposes these give very similar results. 
	\label{fig:onion}}
\end{figure*}

\subsection{Ionization Structure of Neutral Phases}
\label{sec:thermal.ion}

Fig.~\ref{fig:onion} shows the predicted ionization rates as a function of depth, at a representative radius $\sim 25\,$kpc, for the thermal and CR scenarios. We choose this radius because detailed observations of molecular and cold atomic excitation in Perseus exist at this specific radius (references below), and because it is a typical radius for much of the observed molecular and atomic gas in SCCs more broadly. But the qualitative conclusions are not sensitive to the details.

We compare column densities of different observed phases in the ICM as Fig.~\ref{fig:ion.pdepth}, but now also show observational estimates of the ionization rate $\zeta$ for the different phases. These are generally obtained by modeling particle ionization in codes like CLOUDY \citep{ferland:1998.cloudy} to reproduce different observed line ratios and related observables.
For the warm H$\alpha$-emitting gas, we calculate the range of column densities and ionization rates from the profiles observed out to $\sim 25\,$kpc from the BCG in Perseus in \citet{conselice:2001.ngc.1275.perseus.halpha.emission.broad.properties}, using their range of densities and those in \citet{salome:2006.perseus.co.halpha.overall.to.50.kpc.and.cospatial.with.HI.inflow.outflow.like.bouyant.in.inflow} to constrain the range allowed to produce the intensity and keep the gas ionized at the observed level. However the constraints are very similar if we adopt them directly from the fits in \citet{canning:2016.Halpha.CII.OI.CO.modeling.excitation.line.ratios.skin.depths.extreme.excitation.cold.atomic.gas}. 
For cold HI, we take the range of column densities (ionization rates not constrained) allowed from \citet{canning:2016.Halpha.CII.OI.CO.modeling.excitation.line.ratios.skin.depths.extreme.excitation.cold.atomic.gas} for cold clouds at $\sim 30\,$kpc in Perseus, and note this is similar to the standard PDR model and required by FUV shielding \citep{hollenbach.tielens:1999.pdr.review} without forming molecules.
For cold atomic gas (OI, CII, NII), we take the column densities and ionization rates constrained for $\sim25\,$kpc distances from the Perseus core in \citet{mittal:2012.perseus.core.atomic.gas.dust.mass.cold.atomic.lines.to.25.kpc.densities.temperatures.ionization}.
The estimated columns (higher than the shielding threshold) and ionization rates for warm $H_{2}$ come from \citet{ferland:2009.particle.ionization.needed.for.molecular.line.emission.in.cc.perseus} in Perseus at $\sim 30\,$kpc. 
Direct (optically-thin) column density measurements for the cold molecular CO phase are given in \citet{vantyghem:2017.13co.detection.molecular.gas.clusters.direct.column.and.mass} at $\sim 10\,$kpc in RXJ0821+0752. Note that while \citet{vantyghem:2017.13co.detection.molecular.gas.clusters.direct.column.and.mass} do not model the ionization rate, they note it must be much higher than the LISM rate, and \citet{bayet:2011.cosmic.ray.heating.needed.molecular.lines.in.perseus} find for CN, C$_{2}$H, and HCO at $\sim 30\,$kpc in Perseus that  $N_{\rm H} \gtrsim 10^{22}\,{\rm cm^{-2}}$ is required and $\zeta_{\rm cr} > 100\,\zeta_{0}$, with their preferred models completely consistent with the range shown from \citet{mittal:2012.perseus.core.atomic.gas.dust.mass.cold.atomic.lines.to.25.kpc.densities.temperatures.ionization}. 
We also show the column densities require to sufficiently shield to form molecular gas \citep{wolfire:1995.neutral.ism.phases,hollenbach.tielens:1999.pdr.review,tielens:2005.book,draine:ism.book}, assuming a metallicity between $0.1-1\,Z_{\odot}$ consistent with gas estimates at these radii \citep{schmidt:2002.perseus.core.metallicity.temperature.maps,churazov:2003.perseus.profiles,sanders:2004.perseus.profiles,sanders:2007.perseus.profiles.claimed.hardxr.cr.vs.thermal}. 
As discussed in \S~\ref{sec:intro}, the H$\alpha$, molecular, and atomic data all require much larger ionization rates, by a factor $\gtrsim 100$, in these ICM environments compared to the standard LISM background (more akin, as noted there, to the Crab). 

The observations seem to reflect exactly what is predicted in the CR-IC scenario. We stress that the lines for ionization rate in Fig.~\ref{fig:onion} are not fit to the data! They are model \textit{predictions} from a model assuming the X-ray continuum emission is primarily CR-IC. It just happens that this agrees well with the ionization rates observed for all neutral phases at their observed column densities. Only in the H$\alpha$-emitting outermost boundary layers does one have a potential contribution from ionization by the hot thermal electrons. In short, the observed neutral gas properties are essentially the exact expectations of a completely standard ``onion-skin'' model given the CR densities expected in the CR-IC scenario.

In contrast, we see that this cannot be explained simply in the thermal-only scenario. One could, of course, invoke an additional CR population in that scenario, \textit{however} in order to produce enough CR ionization in dense columns, one would clearly need a CR density similar to that in the CR-IC scenario, which brings one to that model instead (at those CR densities, the X-ray surface brightness at these radii would then necessarily be CR-IC dominated, since one cannot ``eliminate'' the CMB as a source of photons for those CRs to IC scatter). We also see that shielding the cold gas with magnetic draping would only make these problems worse, as we also saw for the warm neutral gas density problem in \S~\ref{sec:atomic.allowed}. 

\subsection{Highly Out-of-Equilibrium Thermal Skin-Depth Models: Observational Tests \&\ Tensions}
\label{sec:ion:skins}

In the thermal scenario, it appears that the only way to reconcile the observations here and in \S~\ref{sec:atomic.allowed} is to assume instead that the ionization rates observed in the molecular gas represent highly transient, non-equilibrium structures, for example at mixing boundaries, in extremely thin skin layers. In this scenario, the molecular gas forms above the threshold column, resides primarily at the observed denser columns, but is dredged-out from these deeper layers to columns $\lesssim 10^{20}\,{\rm cm^{-2}}$ where it can be exposed to the hot thermal electrons, which drive most of the observed lines from the surface layers. But this introduces some other serious problems.

(1) The implied ``mixing speed'' and turbulent power would be enormous. In order to actually behave as a skin depth, the molecular gas forming and residing at columns $\sim 10^{22-25}\,{\rm cm^{-2}}$ must reach the ``exposed'' columns in a timescale shorter than its thermochemical equilibration or ionization or sound-crossing times along the way (or else it will be destroyed before reaching this point). From Fig.~\ref{fig:ion.vsr} this implies eddy turnover times $\lesssim 10^{8}-10^{9}\,{\rm s} \sim 3-30\,{\rm yr} = \Delta t_{\rm ion,\,10}\,10\,{\rm yr}$. Given the initial molecular depth scale $\sim N_{\rm H,\,mol}/n_{\rm gas,\,mol} \sim 30\,{\rm pc}\,N_{\rm H,\,mol,\,24} n_{\rm mol,\,4}^{-1}$ ($N_{\rm H,\,mol} \equiv N_{\rm H,\,mol,\,24}\,10^{24}\,{\rm cm^{-2}}$, $n_{\rm gas,\,mol} \equiv n_{\rm mol,\,4} 10^{4}\,{\rm cm^{-3}}$)  this would imply effective mixing velocities $v \sim 3\times 10^{6}\,{\rm km\,s^{-1}}\,N_{\rm H,\,mol,\,24}\,n_{\rm mol,\,4}^{-1}\,\Delta t_{\rm ion,\,10}^{-1}$, i.e.\ relativistic turbulence on $\sim 1-100\,$pc scales! The implied turbulent dissipation rates are correspondingly enormous: $\sim 10^{57}\,{\rm erg\,s^{-1}}\,(M_{\rm mol}/10^{9}\,M_{\odot})\,N_{\rm H,\,mol,\,24}^{2}\,n_{\rm mol,\,4}^{-2}\,\Delta t_{\rm ion,\,10}^{-3}$ ($\sim 10^{12}$ times the X-ray cooling luminosity or AGN/jet kinetic power). Obviously these velocities are orders-of-magnitude larger than the observed linewidths of the cool phases ($\sim 50-200\,{\rm km\,s^{-1}}$ at the locations where the emission peaks;\footnote{As noted by the authors, given their resolution some of this linewidth almost certainly comes from unresolved bulk velocity gradients, so we should treat it as an observed upper limit to the turbulent velocities, especially on the much smaller spatial scales of  the hypothetical ``skins.''} \citealt{mittal:2012.perseus.core.atomic.gas.dust.mass.cold.atomic.lines.to.25.kpc.densities.temperatures.ionization,vantyghem:2017.13co.detection.molecular.gas.clusters.direct.column.and.mass}) and the dissipation rates are many orders of magnitude larger than any observed emission at any wavelengths in these systems.

To reduce this to a physically plausible level, one could try to argue that the turbulence is confined \textit{only} to a tiny volume just at and below the skin (a couple times the skin depth), say to $N_{\rm H} \sim 10^{20}\,{\rm cm^{-2}}$ (involving a much lower mass $\ll 10^{4}\,{\rm M}_{\odot}$), which would still imply turbulent mixing speeds in the skin of $\sim 500-1000\,{\rm km\,s^{-1}}$ and turbulent dissipation rates of $\sim 10^{45}\,{\rm erg\,s^{-1}}$ \textit{just within the skin depths} of $\sim 0.003\,$pc, i.e.\ coming from an area-filling-factor of just $\sim 10^{-7}$ of the CC (which would make the FIR emission from a single molecular filament/clump in Perseus among the brightest known FIR point sources in the Universe, much brighter than the BCG itself). But then the gas just below the skin would not have enough column/shielding to form molecules, and the mixing layers would be depleted in just a few years, so one immediately arrives back at the problem of having to ``dredge up'' material from deeper/larger $N_{\rm H}$, let alone the problem of having the turbulence instantly ``appear'' only in some incredibly tiny zone, with no power on larger scales. To remedy that problem, one could try to assume that the density $n$ increases rapidly with depth $N_{\rm H}$, such that the depth can be reached on a timescale $\sim \Delta t_{\rm ion}$, giving $n \sim N_{\rm H}/(\Delta t_{\rm ion} v_{\rm turb})$ with $v_{\rm turb}$ set to the actual observed linewidths of the cool gas, $\lesssim 200\,{\rm km\,s^{-1}}$. But then that, in turn, would imply the molecular and cold atomic phases at high $N_{\rm H}$ have unphysically large densities, e.g.\ $n/{\rm cm^{-3}} \gtrsim 10^{7}$ or $\gtrsim 10^{8}$ for OI/CII/NII and CO, respectively, where the line ratios observed require $n/{\rm cm^{-3}}  \sim (500-700)$ for OI/CII/NII and $\sim (10^{3}-10^{4})$ for CO \citep{mittal:2012.perseus.core.atomic.gas.dust.mass.cold.atomic.lines.to.25.kpc.densities.temperatures.ionization,vantyghem:2017.13co.detection.molecular.gas.clusters.direct.column.and.mass}. 

(2) This also implies an incredibly huge rate $\dot{M}_{\rm skin}$ of cycling mass back and forth into and out of atomic+molecular phases to replenish the ``skin layers.'' At any given time, reproducing the total molecular emission observed in these clusters would require masses of at least $\gtrsim 5000\,M_{\odot}$ of warm H$_{2}$ in the ``active'' skin layers \citep{ferland:2008.molecular.emission.in.cooling.flow.filaments.shielding.excitation.models,ferland:2009.particle.ionization.needed.for.molecular.line.emission.in.cc.perseus}, and somewhat larger masses in excited cold atomic gas and CO \citep{mittal:2012.perseus.core.atomic.gas.dust.mass.cold.atomic.lines.to.25.kpc.densities.temperatures.ionization,vantyghem:2017.13co.detection.molecular.gas.clusters.direct.column.and.mass}. But given their lifetimes above, this implies $\dot{M}_{\rm skin} \gtrsim 1000\,{\rm M_{\odot}\,yr^{-1}}$. Even assuming efficient mixing as above, this would deplete the entire observed molecular gas reservoirs spread across tens of kpc in $\lesssim 1\,$Myr, so there must be a corresponding enormous mass flux into those reservoirs (e.g.\ an enormous cooling flow), with the same unrealistically powerful turbulent mixing. To maintain any hot-phase gas there would also have to be a corresponding $\dot{M}$ of mass flux from the hot reservoir at $\gtrsim 100\,$kpc making it into smaller radii. But there is no evidence of this cooling or intermediate-temperature gas anywhere in the cluster. Moreover, this would have to be in tight local balance everywhere in the cluster (given the large fraction of the volume of the central tens of kpc with neutral gas) -- no sub-region could locally be allowed to cool with relatively weak local turbulence for even $\sim 1\,$Myr ($\sim 0.1\%$ of the dynamical time), or it would over-predict the amount of cold gas by a large factor.

(3) Even taking the tiny-volume-filling factor models above, the minimum implied ram pressure of the colder gas, $P_{\rm ram} \sim \rho\,v_{\rm turb}^{2}/2 \sim 5000\,{\rm cm^{-3}\,keV}\,n_{\rm mol,\,4}\,(v_{\rm turb}/200\,{\rm km\,s^{-1}})^{2} \sim 10^{12}\,{\rm cm^{-3}\,keV}\,N_{\rm H,\,mol,\,24}^{2}\,n_{\rm mol,\,4}^{-1}\,\Delta t_{\rm ion,\,10}^{-1}$, vastly exceeds the confining ram pressure of the hot phase in the thermal-only picture ($P_{\rm hot} \sim 0.05\,{\rm cm^{-3}\,keV}\,(n_{\rm X,\,hot}/0.01\,{\rm cm^{-3}})\,(T_{\rm X,\,hot}/5\,{\rm keV})$. So rather than steadily mix or dredge new material to the surface layer, the cold filaments/clouds should simply \textit{explode}, meaning their lifetime should not be longer than a single crossing time, i.e.\ a single ionization time of a few years. Tiny clumps should then be moving independently and ballistically throughout the cluster, rather than maintaining the observed coherent filamentary structure. To avoid this, one could assume a confining magnetic pressure $P_{\rm B} \gtrsim P_{\rm ram}$, but this implies the volume-filling hot phase must have $\beta \ll 10^{-5}$, or $B/{\rm \mu G} \gtrsim 10^{4}\,n_{\rm mol,\,4}^{1/2}\,(v_{\rm turb}/200\,{\rm km\,s^{-1}}) \sim 10^{8}\,N_{\rm H,\,mol,\,24}\,n_{\rm mol,\,4}^{-1/2}\,\Delta t_{\rm ion,\,10}$. This is many orders-of-magnitude larger than already ruled-out field strengths from observations (\S~\ref{sec:atomic.allowed.B}), and would imply the entire hot gas supply of the cluster is actually gravitationally unbound. Trying to reduce the confining pressure to $\beta \gtrsim 1$ by invoking lower velocities requires an even thinner, denser mixing layer, predicting e.g.\ $n/{\rm cm^{-3}} \gtrsim (10^{5},\,10^{10},\,10^{12})$ for (H$\alpha$, OI/CII/NII, CO), respectively, compared to $\sim (10^{0-1.5},\,10^{2.5-3},\,10^{3-4})$ observed, as well as other obviously unphysical results (like all the CO coming from clouds with size of $\sim 100\,$km!).

\begin{figure*}
	\centering
	\includegraphics[width=0.98\textwidth]{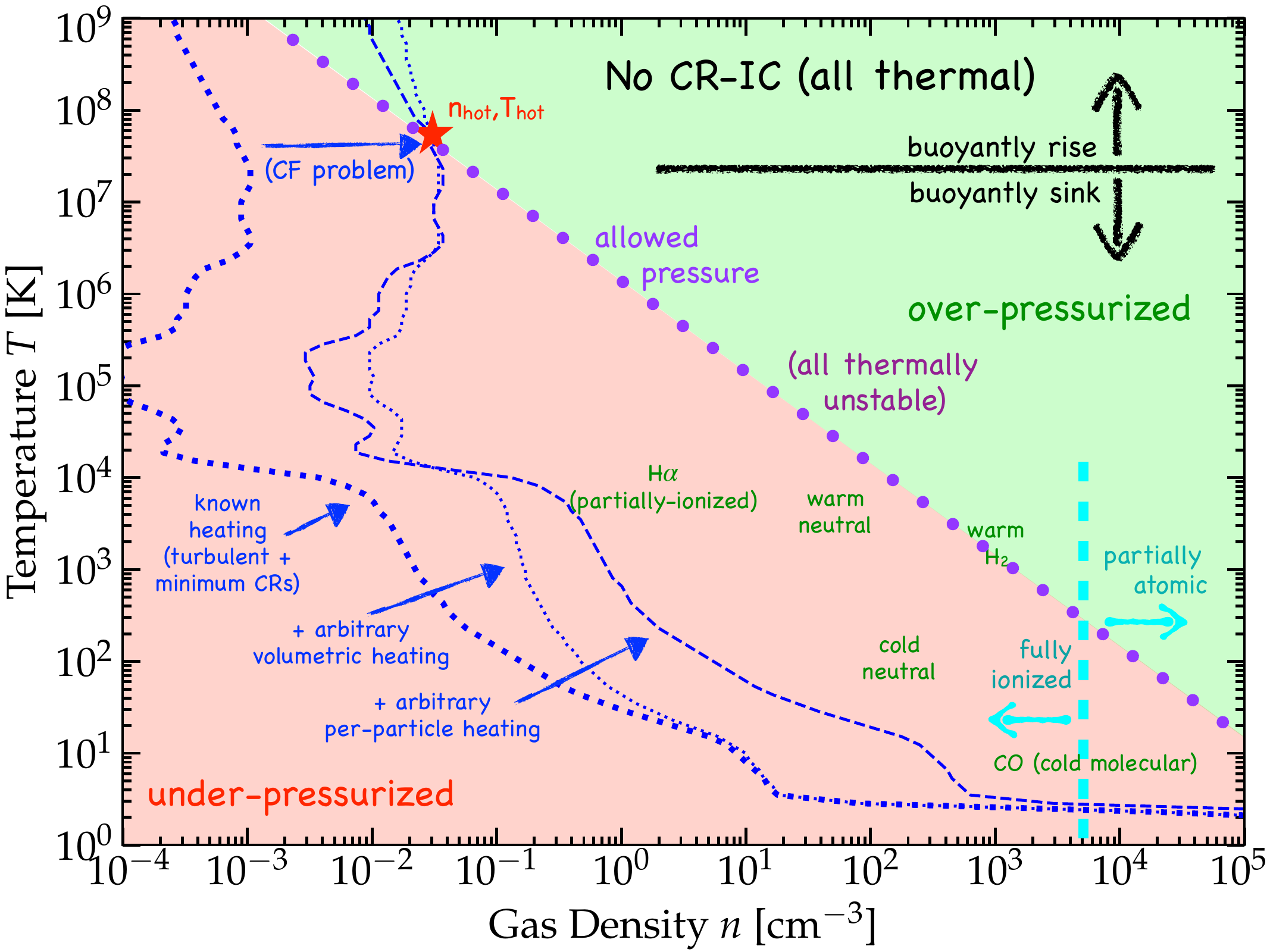}
	\caption{Thermal phase-structure constraints for gas in the ``no CR-IC'' (thermal-only) models at $R\sim 25\,$kpc as Fig.~\ref{fig:onion} (\S~\ref{sec:phases:thermal}). 
	We show observed cooler phases at approximate $n$, $T$ measured, and show the X-ray inferred $n$, $T$ of the diffuse ``hot'' phase (Fig.~\ref{fig:rho.p}), and denote whether gas would be ``over-pressurized'' or ``under-pressurized relative to this (with the allowed thermal-pressure equilibrium $n kT = n_{\rm hot} k T_{\rm hot}$ line). All gas along the allowed pressure line is thermally unstable owing to isobaric cooling. 
	We denote the critical temperature $\sim T_{\rm vir}$ calculated from the pressure profile, above/below which gas would buoyantly rise/sink. 
	Lines show $(n,\,T)$ values where cooling balances heating (\textit{thick}); the fact that this does not go through $(n_{\rm hot},\,T_{\rm hot})$ is one manifestation of the CF problem (gas in the SCC should cool rapidly, some other heating is needed). So we add either a uniform volumetric or per-particle heating rate to offset cooling from the X-ray inferred hot phase, and show their predictions as well. 
	We also show the threshold density for neutral gas (to balance hot electron ionization).
	Even with this added cooling, the observed neutral+molecular phases are not explained. They are also out of thermal pressure equilibrium, thermally unstable, and should be over-ionized. They must be transient/disequilibrium in thermal-only models.
	\label{fig:phase.noCR}}
\end{figure*}

\section{Thermal Structure within the Multi-Phase Gas}
\label{sec:phases}

Figs.~\ref{fig:phase.noCR}-\ref{fig:phase.wCR} expand on this to show the viable phase structure ($n$-$T$) of multi-phase gas at the same radii $\sim 25\,$kpc well interior to the CC radius where multi-phase gas is observed. 

\subsection{Thermal Scenario}
\label{sec:phases:thermal}

Fig.~\ref{fig:phase.noCR} first considers this in the thermal scenario. 
First, we note the observed volume-filling phase $n_{\rm hot}$, $T_{\rm hot}$ from X-ray observations, interpreted as all thermal emission. 
This defines the thermal pressure equilibrium $P = P_{\rm therm} = n_{\rm hot}\,k_{B} T_{\rm hot}$. We highlight gas which is over-or-under-pressurized and therefore should not exist in steady-state. Crucially, in thermal-only models, gas is generally assumed to necessarily exist in thermal pressure equilibrium, so it is restricted to lie along a line in this plot (shown). 

\subsubsection{Neutral Gas Would Be Under-Pressurized and Over-Ionized}
\label{sec:phases:thermal:ion.pressure}

We show approximate locations from the observations in Figs.~\ref{fig:rho.allowed} \&\ \ref{fig:onion} of different emitting phases of gas including H$\alpha$, warm neutral (atomic) gas, warm H2, cold neutral gas, and CO (cold molecular gas). 
Immediately we see (as has been widely noted before) that almost all of these phases appear to be under-pressurized. In a thermal scenario, one must therefore invoke either completely transient out-of-equilibrium structure, or large magnetic pressure (but this requires magnetic comparable to ambient pressure, i.e.\ $\beta \sim 1$, which immediately contradicts upper limits on the field strengths per \S~\ref{sec:atomic.allowed}, \ref{sec:atomic.allowed.B}). 

We also show the minimum density for neutral gas from Fig.~\ref{fig:rho.allowed}. Almost all the observed neutral phases reside at lower densities than this: thus again we see the problem from \S~\ref{sec:atomic.allowed}, that these should be immediately over-ionized. 

\subsubsection{Buoyancy}
\label{sec:phases:thermal:buoyancy}

The radial momentum equation for a parcel of gas dominated by gravity and pressure forces (in a smooth, spherically-symmetric halo) is $\partial_{t} (\rho\, u_{r}) \approx  -\rho \partial_{r} \Phi - \partial_{r} \nabla P = -\rho\,V_{c}^{2}(r)/r + \alpha_{P} P/r$ (with the logarithmic slope $\alpha_{P} \equiv |\partial \ln P/\partial \ln r|$. Given an ambient pressure profile $\alpha_{P}$ and potential/circular velocity $V_{c}(r)$, in a thermal scenario $P \approx P_{\rm thermal} = n k_{B} T = \rho \,k_{B} T/\mu m_{p}$, this becomes $\partial_{t} (\rho\, u_{r}) \rightarrow (\rho/r)\,( k_{B} T/\mu m_{p} - V_{c}^{2} )$. So at a given radius $r$ the buoyancy of a parcel of gas is determined by its temperature: above a critical temperature $T_{\rm buoy} = \mu m_{p} V_{c}^{2} / k_{B}$ gas will buoyantly rise, while below $T_{\rm buoy}$ it will sink. We show this (here $T_{\rm buoy} \sim 2.4\times 10^{7}\,{\rm K} \sim 2\,{\rm keV}$). This predicts that all the neutral phases should be sinking, while the volume-filling phase should be rising -- plausible behavior for both.

\subsubsection{Cooling Physics: The Cooling Flow Problem and Lack of Stable Neutral Phases}
\label{sec:phases:thermal:thermo}

Finally, we also plot the equilibrium line where heating is balanced by radiative cooling. For cooling rates, we take the tabulated cooling rates as a function of gas density, metallicity, and temperature from \citet{hopkins:fire2.methods,hopkins:fire3.methods,hopkins:superzoom.overview,grudic:starforge.methods}, which cover the entire density and temperature range shown here. 
For heating, we first consider the sum of known turbulent heating, plus CR heating by a CR population constrained to not dominate the X-ray emission. Specifically we use the CR density estimate (really a lower-limit to the true CR density since it was based on assuming no CR contribution to soft X-rays, just explaining hard X-rays) from \citet{sanders:2007.perseus.profiles.claimed.hardxr.cr.vs.thermal} -- if we assume instead a LISM-like background this heating rate is even lower. We then compute the CR heating following CLOUDY-like calculations or our default model (but assuming this spectrum), for all the thermalized components (primarily Coulomb heating, here; see \paperthree). For turbulent heating (dominant in this scenario), we assume from observations of linewidths by Hitomi \citep{hitomi:2016.perseus.weak.turb} and XRISM \citep{xrism:2026.perseus.turbulence} as well as surface brightness fluctuations (interpreted as pure-thermal effects; \citealt{zhuravleva:2018.cluster.turb.props.from.xrays}) a sonic Mach number $\sim 0.1$ on scales $\lambda_{\rm turb} \sim R$ (where almost all the power is concentrated at each radius in the surface-brightness fluctuations; see \citealt{sanders:2020.bulk.flows.perseus.estimation.density.fluctuations.turbulence}), so $\dot{e}_{\rm turb}\sim \rho v_{\rm turb}^{3} / \lambda_{\rm turb}  \sim \rho\,\mathcal{M}^{3} c_{s}^{3} / R$.\footnote{Note that this neglects many subtle and still-open questions about ``turbulent heating'' in clusters, such as the nature of the power spectrum; the question of whether or not ``turbulence,'' let alone a cascade, can even exist \citep{arzamasskiy:2023.kinetic.turbulence.high.beta,majeski:2024.self.organization.high.beta.turbulence}; the dissipation mechanisms \citep{bowen:2024.turb.collisionless.mediation.cyclotron,stawarz:2024.collisionless.turbulence.reconnection.review}; whether turbulence (even if it has more than sufficient total power to balance cooling) can effectively propagate out from the driving region near the BCG/jet shocks to effectively isotropically heat the entire volume of the CC as required without severely violating upper limits on turbulent power and velocities \citep{bambic:2018.cluster.heating.turbulence.propagation,liu:2021.weak.turbulence.cluster.cores,xrism:2025.centaurus.very.weak.turbulence.motion.away.from.jet.wind}; whether the primary actual ``heating'' effect of turbulence would be advecting cooler gas into contact with the hotter gas reservoir outside the cooling radius, which then mixes or conducts, instead of turbulent dissipation \citep{parrish.2008:hbi.sims,parrish.2008:mti.sims,2009ApJ...699..348S,parrish:turbulence.w.conduction.regulates.cooling.flows,parrish.2012:anisotropic.viscosity.bouyancy.instability.effects,sharma.2010:thermal.anisotropic.conduction.instability.clusters,sharma.2012:thermal.instability.precipitation.coolingflows,mccourt.2011:bouyancy.instability.saturation,su:2021.agn.jet.params.vs.quenching,su:2023.jet.quenching.criteria.vs.halo.mass.fire,su:2024.fire.jet.sim.using.acc.jet.prescriptions.from.cho.multiscale.experiments}; and the questions of whether measured ``turbulent'' heating is really localized shock heating and/or whether turbulence would necessarily steepen into or produce shocks, such that shock heating always dominates over turbulent dissipation \citep{2006MNRAS.370..415M,2010PhRvE..81a6318L,2010ApJ...720..742K,2020PhRvX..10c1021M,liu:2017.shock.heating.agn.clusters.always.dominates.turbulent.heating,kriel:2025.mhd.turb.sims.shock.steepening}. Given, however, that we arbitrarily allow for unknown sources of per-particle or volumetric heating factors varying by factors of $\sim 100$ and show this does not change our conclusions, these details will not be important for our discussion.} With these heating and cooling rates in mind, one can then solve for the value of $n$ at each $T$ at which heating and cooling are in balance, shown.

We immediately see that \textit{no} values of $n$, $T$ along the allowed pressure-equilibrium line, including the observed volume-filling $n_{\rm hot}$, $T_{\rm hot}$, agree with heating/cooling equilibrium. At $T_{\rm hot}$, $n_{\rm hot}$ is about a factor of $\sim 10-20$ more dense than the equilibrium value. This is just a restatement of the cooling-flow (CF) problem. Taking the known turbulent+minimal CR heating, the diffuse hot gas appears to be cooling at a rate a hundred  times faster than it is being heated.
\footnote{This might appear to contradict some claims regarding turbulent heating being sufficient to offset cooling flows in the literature, e.g.\ \citealt{zhuravleva:2015.turbulence.estimates.in.clusters.from.surface.brightness.fluctuations.perseus,zhuravleva:2018.cluster.turb.props.from.xrays,li:2025.surface.brightness.fluctuations.nearby.clusters.claim.turb.equals.cooling.but.requires.super.extreme.model.pushing.more.like.three.dex.too.low}. However we stress that our equations are consistent with theirs for the turbulent heating rate and we assume the optimal (volume-filling) case. The difference owes to, in the turbulent heating rate $\propto \delta v_{\rm turb,\,1D,\,k}^{3}\,k$, (1) using the Hitomi measurement for the velocity, consistent with or even larger than recent XRISM measurements \citep{hitomi:2016.perseus.weak.turb,xrism:2025.centaurus.very.weak.turbulence.motion.away.from.jet.wind}, which is a factor of a couple lower than that inferred indirectly from surface brightness fluctuations in \citet{zhuravleva:2015.turbulence.estimates.in.clusters.from.surface.brightness.fluctuations.perseus}; and (2) using $k = k_{\rm turb}$ where this is measured (the cooling radius, $\sim 90\,$kpc in the specific example of Perseus in \citealt{zhuravleva:2018.cluster.turb.props.from.xrays} Fig.~12), as opposed to the much smaller values $\lambda_{\rm turb} \sim 1-10\,$kpc which is taken therein. But since we allow for arbitrary volumetric or per-particle heating rates up to $\sim 100$ times higher, designed by construction to match the cooling, in Fig.~\ref{fig:phase.noCR}, our conclusions are completely independent of the true turbulent heating rate, and we are agnostic to any of these details \citep[for more detailed discussion, see also][]{vazza:2026.turbulence.cluster.interpretations}.} In order to explain how gas is not rapidly cooling out of the medium, some \textit{other}, unknown heating source (usually attributed to AGN feedback) must be invoked. 

To represent this, we simply add an arbitrary heating term. We consider both a uniform volumetric heating term ($\dot{e}_{\rm heat} \propto n^{0}$) and a per-particle heating term ($\dot{e}_{\rm heat} \propto n^{1}$), with normalization chosen to offset the CF problem. So these lines go through $n_{\rm hot}$, $T_{\rm hot}$ precisely by construction. 

However, we see that even when we do this, there is \textit{no} other point at which the resulting curves lie on the thermal pressure equilibrium line. Moreover, all of the observed neutral phases lie well to the right of these lines. This means that \textit{yet another} new heating mechanism must be invoked to explain their mere existence (not just their excitation). This is what is argued for in e.g.\ \citet{ferland:2009.particle.ionization.needed.for.molecular.line.emission.in.cc.perseus}, where the authors note essentially the same issue, and are forced to invoke orders-of-magnitude larger particle ionization+heating rates to explain the existence of these phases.

\begin{figure*}
	\centering
	\includegraphics[width=0.98\textwidth]{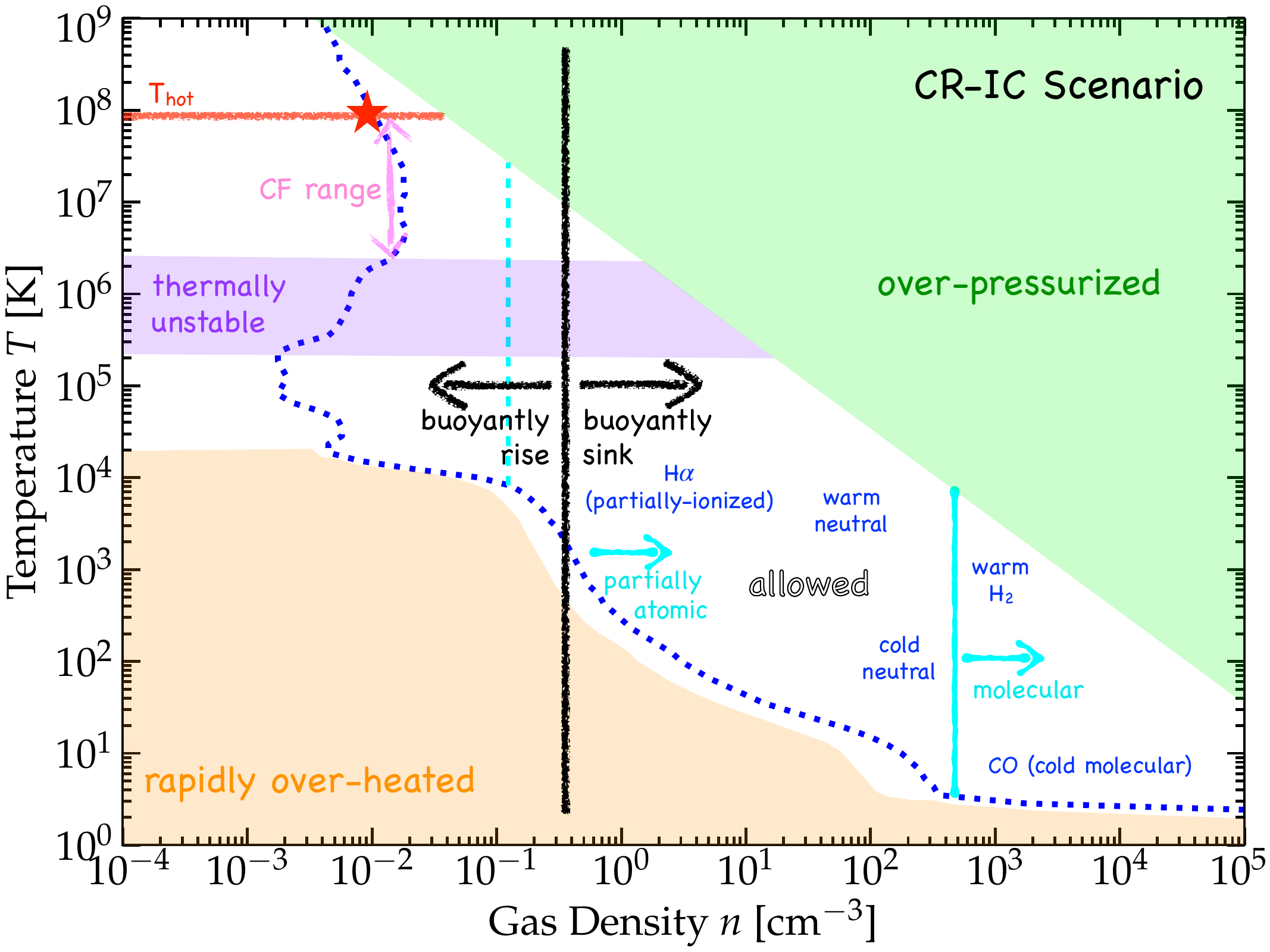}
	\caption{As Fig.~\ref{fig:phase.noCR}, but for the CR-IC (ACRH) models (\S~\ref{sec:phases:cr}). 
	We denote where gas would be over-pressurized relative to total pressure; or rapidly over-heated; where (as a function now of density) gas should buoyantly rise/sink; and where it should be atomic (vertical dashed threshold) or molecular; where it is thermally unstable; and the thermal equilibrium (cooling = heating) curve for the CR volumetric heating rate (mean CR density in the model at this $R$) alone. 
	Here the ``true'' $(n_{\rm hot},\,T_{\rm hot})$ (Fig.~\ref{fig:rho.p}) lies on this equilibrium: because CR-IC has boosted the apparent SCC X-ray cooling rate, there is no actual CF ``problem.'' All the observed cooler phases reside within the allowed range and are expected in a quasi-steady state, equilibrium model of multiphase cooling, with atomic/molecular transitions predicted where observed. 
	Some additional heating in the denser gas (compared to the volume-averaged heating rate) should be present, from e.g.\ local turbulence or collapse or shocks, but the same is true of these phases in the ISM.
	\label{fig:phase.wCR}}
\end{figure*}

\subsection{CR-IC Scenario}
\label{sec:phases:cr}

Fig.~\ref{fig:phase.wCR} repeats the exercise from Fig.~\ref{fig:phase.noCR}, but for the CR-IC scenario.

\subsubsection{Neutral Gas Is Allowed at Observed Densities and Temperatures}
\label{sec:phases:cr:ion.pressure}

Consistent with what we saw previously, a broad range of densities are allowed. There is still a density above which the gas is over-pressurized, but it can have arbitrarily low \textit{thermal} pressure given total CR pressure dominates. Below some $n$, gas will be rapidly over-heated if it is in neutral phases and low-temperatures, by the ambient+CR+photo-ionization heating, but this allows orders-of-magnitude freedom in both $n$ and $T$ at these radii.

Specifically, all of the observed phases lie within the ``allowed'' regime. Per Fig.~\ref{fig:rho.allowed}, the minimum density for atomic gas is much lower. The observed atomic phases reside at/above precisely the densities where the gas is predicted to be allowed to become partially atomic. Moreover if we take Fig.~\ref{fig:onion} and assume a reasonable size of the neutral gas structures ($\mathcal{O}({\rm pc})$), then the usual shielding threshold for molecular gas formation becomes a density threshold here at roughly the observed transition point (i.e.\ as the gas deeper interior becomes denser than $\sim 10^{3}\,{\rm cm^{-3}}$ it should become mostly molecular, as observed).

\subsubsection{Buoyancy}
\label{sec:phases:cr:buoyancy}

In CR pressure-dominated halos ($P \approx P_{\rm cr}$), the pressure gradient $d P/dr \approx d P_{\rm cr}/dr$ is independent of $\rho$ to leading order, so buoyancy (given by the ratio of $dP/dr$ to gravity $\rho\,V_{c}^{2}/R$; see \S~\ref{sec:phases:thermal:buoyancy}) is determined by \textit{density}, not temperature (see \citealt{Ipav75,Brei91,Ever08,Dorf12,uhlig:2012.cosmic.ray.streaming.winds,hanasz:2013.cosmic.ray.winds,booth:2013.cr.wind.early.idealized.disk.sims,Pakm16,lazarian:2016.cr.wave.damping,Rusz17,wiener:2017.cr.streaming.winds,zweibel:cr.feedback.review,Mao18:cr.winds.uplift.from.pressure,Jaco18,farber:decoupled.crs.in.neutral.gas,holguin:2019.cr.streaming.turb.damping.cr.galactic.winds,hopkins:2020.cr.outflows.to.mpc.scales,crocker:2021.starburst.no.cr.winds.only.lower.density.galaxies,girichidis:2021.cr.transport.w.spectral.reconnection.hack,quataert:2021.cr.outflows.diffusion.staircase,quataert:2022.isothermal.streaming.wind.analytic.cr.wind.models,thomas:2022.self-confinement.non.eqm.dynamics,sike:2024.cr.winds.pfrommer.model.launch.warm.gas} for extensive analytic and simulation examples). There is a critical density $\rho_{\rm crit} \equiv |d P_{\rm cr}/dr |\,R/V_{c}^{2}$ below which gas buoyantly rises, above which it will sink. We see that all of the atomic phases should be sinking, while the diffuse hot (X-ray emitting) gas should be rising. So even though the physics is quite different from the thermal case, we obtain the same result in terms of buoyancy being dominant and which gas sinks or floats.

\subsubsection{Cooling Physics: There is No Cooling Flow Problem, and Observed Phases are Expected}
\label{sec:phases:cr:thermo}

Now consider heating-cooling equality, per \S~\ref{sec:phases:thermal:thermo}. We assume $\mathcal{M}=0.1$ turbulence, plus CR heating, but the latter now calculated self-consistently from the evolved CR spectrum in the model.\footnote{We include the direct Coulomb+ionization heating as determined self-consistently from the same CR models already invoked. As discussed in e.g.\ \citet{ruszkowski:2018.filament.heating.magnetic.waves.from.crs}, CRs could also heat the gas by exciting gyro-scale waves which eventually thermalize, i.e.\ CR ``streaming losses'' \citep{wentzel:1968.mhd.wave.cr.coupling,kulsrud.1969:streaming.instability,1975MNRAS.173..245S}, which propagate along field lines heating at a maximal rate (assuming the energy is thermalized) $Q_{\rm stream} \approx P_{\rm cr} \nabla \cdot \bar{v}_{A} \approx (e_{\rm cr}/6)| {\bf v}_{A} \cdot \nabla \ln{\rho}|$, while the ``direct'' CR spectrally-integrated Coulomb+ionization heating rates scale as $Q_{\rm Coul+ion} \propto n_{\rm cr}\,n_{\rm gas}$, so for the CR spectra of interest with a peak at $E_{\rm cr}^{\rm peak} \sim 0.1-1$\,GeV (\paperthree), the ratio is $Q_{\rm Coul+ion}/Q_{\rm stream} \sim 2000\,(n_{\rm gas}/100\,{\rm cm^{-3}})^{1/2}\,(N_{\rm H}/10^{22})\,({\rm \mu G}/B)\,| \cos{(\theta)}\, \partial\ln{\rho}/\partial \ln{\ell} |^{-1}$ where $\cos{\theta} \equiv \bhat \cdot \hat{\ell}$ is the projection of the field along the density gradient directly into the cloud along the axis $\ell \sim N_{\rm H}/n_{\rm gas}$ (zero for a ``perfectly draped'' cloud/filament). So for the warm H$\alpha$ streaming and Coulomb heating could be comparable for reasonable field strengths (as argued in \citealt{ruszkowski:2018.filament.heating.magnetic.waves.from.crs}), while for the neutral phases $Q_{\rm Coul+ion} \gg Q_{\rm stream}$.} First, we see this goes right through the observed \textit{true} $n_{\rm hot}$, $T_{\rm hot}$ in the CR-IC model. In other words, \textit{there is no CF problem in the CR-IC model.} This is the major point of \papertwo\ and \paperthree\ -- in the CR-IC scenario, the ``real'' cooling rate is exactly what is expected, and perfectly reasonable (more like $\sim 10\,{\rm M_{\odot}\,yr^{-1}}$ in a cluster like Perseus). The ``apparent'' cooling rate -- the source of the CF problem -- is boosted by the CR-IC emission making it look like there is much more cooling happening (and therefore that the densities are much higher than in reality). 

Next, note that gas will not cool in local thermal pressure equilibrium -- i.e.\ the cooling will be closer to isochoric than isobaric. This means that only a narrow band of temperatures are thermally unstable in Fig.~\ref{fig:phase.wCR}: between $\sim 0.22 - 2.8 \times 10^{6}\,{\rm K}$, or $\sim 0.02-0.2\,{\rm keV}$.\footnote{There is technically a very small band of thermal instability between $\sim 1.8-2.3\times10^{4}\,{\rm K}$ in Fig.~\ref{fig:phase.wCR}, and perhaps others owing to tiny ``wiggles'' in the cooling function, but these are so narrow they are not interesting.}. So gas will rapidly move through those phases. This naturally explains why classical CF models fit to these clusters appear to require a cutoff at temperatures at least $\gtrsim 0.1-0.2$\,keV (within a factor of a few of the maximum temperature; see e.g.\ \citealt{peterson:2006.cooling.flow.problem.review.summary}) -- the gas really does drop out if it tries to cool to those temperatures, while a steady-state temperature distribution (not necessarily a true CF, but fit-able to CF-like multi-temperature models) is at least allowed between this and the hot gas temperature (though because of the aforementioned heating, most of the gas can simply ``sit'' at the hot temperature stably). But all the cooler phases are similarly quasi-stable.

Finally, note that many of the cold phases lie quite close to this line and partially overlap it (including H$\alpha$, cold neutral, and cold molecular/CO). The warm neutral and warm H2 do require some additional heating, but this is quite plausible and in fact the same is true for the ISM and standard molecular clouds: they can easily be heated locally by shocks/stronger turbulence (as is typical in the LISM in local GMCs), for example, or gravitational collapse, or additional CR heating if the CRs are quasi-adiabatic (dragged with the gas owing to finite streaming/diffusion times on these very large scales; see \citealt{butsky:2020.cr.fx.thermal.instab.cgm,ji:fire.cr.cgm,weber:2025.cr.thermal.instab.cgm.fx.dept.transport.like.butsky.study}).

\section{Conclusions}
\label{sec:conclusions}

It has been suggested that much of the X-ray emission from SCC centers could instead come from CR-IC, as CRs stream from central radio galaxies and their spectra become soft and more thermal-like. Here, we investigate the consequences of those models for observed multi-phase cool gas in SCCs like Perseus. 
There are several key differences between these CR-IC models and the traditional models which assume (almost) all the X-ray emission is thermal cooling emission. They predict CR pressure is large, which means different phases should not be in strict thermal pressure equilibrium and drives buoyant motions of the gas, they contribute significant Coulomb heating of hot gas, they imply lower true physical background gas densities and cooling rates and thermal pressure, and the CR ``bath'' provides a source of strong ionization/excitation for dense/cold phases. 

We show that as a result (in the CR-IC models), the thermal phases (densities, temperatures, ionization states, excitation) of gas in SCCs, notably the warm and cold atomic and molecular phases as well as H$\alpha$-emitting gas, all have natural explanations. These can all be in local thermochemical equilibrium, and their column densities, ionization rates/excitation, and densities measured all appear to be consistent with both the allowed range of background pressures/densities, and with standard ``onion skin'' models. Basically, these regions look similar to ISM regions like the Crab, because they see a similar CR intensity (just much lower-energy CRs, which have survived $\sim$\,Gyr propagation times, and therefore emit primarily in $\sim$\,keV IC and $\sim$\,MHz synchrotron). As observed, they do not have to be in local thermal pressure equilibrium with each other or the apparent hot ambient gas, because CR pressure is significant (and because the hot gas pressure is over-estimated owing to CR-IC). This also allows different phases to co-exist at similar radii, as seen in simulations of CR-dominated CGM halos, and CR heating stabilizes and truncates the range of temperatures seen in both X-ray cooling flow fits and cooler atomic/molecular phases. Buoyancy in the inner, CR pressurized region ($\lesssim 5-80\,$kpc) is determined primarily by gas density, with the volume-filling hot gas at densities $\lesssim 0.1\,{\rm cm^{-3}}$ rising while the denser, partially-neutral gas at $\gtrsim 1\,{\rm cm^{-3}}$ sinks. Independent tests for the existence of the ``bath'' of low-energy CRs associated with ACRHs are extensively discussed in \papertwo\ \&\ \paperthree; these include resolved comparison of soft X-ray and optical/UV spectroscopy and metallicities, independent Sunyzaev-Zeldovich pressure measurements or fast radio burst (FRB) disperson measure/column density measurements, ultra low-frequency radio synchrotron, and $\gamma$-ray upper limits.

In contrast, in the traditional interpretation where one assumes all the X-rays come from thermal gas cooling, it is much more challenging to explain the properties of these phases. They cannot be in either dynamical or pressure or chemical/ionization equilibrium and standard onion-skin models predict the incorrect properties for the emission. Instead, as many previous studies have noted, one is forced to assume that the observed emission from these phases comes from gas which is in highly out-of-equilibrium (both thermodynamically and chemically) extremely small-scale (down to $\sim$\,au-scale) ``skin'' layers in e.g.\ mixing boundaries. Aside from the question of how these form and whether they actually can exist, this introduces a number of other challenges. One needs to invoke very strong magnetic fields to hold up the gas, draped in a geometrically special configuration to suppress over-ionization by the hot gas in the layer surface, which requires $\beta \lesssim 1$ in apparent contradiction with different magnetic field constraints (Faraday rotation, synchrotron, dynamical, and Zeeman splitting; \S~\ref{sec:atomic.allowed.B}). The gas must be ``dredged up'' from dense layers (dense enough to shield to form molecules and explain the observed high-column-density systems) to the skin highly supersonically, implying unphysically large turbulent power and overall mixing energetics (and linewidths and far-infrared point-like luminosities from the atomic filaments much larger than observed), and because of the short timescales involved the cluster must be replenishing cold and hot phases at enormous rates ($\sim 1000\,{\rm M_{\odot}\,yr^{-1}}$) in fine-tuned balance with mixing, with even larger magnetic fields ($\beta \ll 1$) in the external medium to confine the implied turbulence and prevent filaments from self-desctructing (\S~\ref{sec:ion:skins}). 

We conclude that even if some aspects of the pure-thermal model cannot yet be strictly ruled-out, an ACRH model presents a simple and natural explanation for the observed properties of multiphase cool gas in SCCs.

\begin{acknowledgements}
Support for PFH was provided by a Simons Investigator Grant. We thank Eliot Quataert for a number of helpful discussions.
\end{acknowledgements}

\bibliographystyle{mn2e}
\bibliography{ms_extracted}

\end{document}